\documentclass[%
    aip, cha,
    amsmath,amssymb,
    reprint,%
]{revtex4-1}

\usepackage{graphicx}
\usepackage{dcolumn}
\usepackage{bm}
\usepackage{booktabs}

\usepackage[utf8]{inputenc}
\usepackage[T1]{fontenc}
\usepackage{mathptmx}
\usepackage{etoolbox}

\makeatletter
\def\@email#1#2{%
    \endgroup
    \patchcmd{\titleblock@produce}
    {\frontmatter@RRAPformat}
    {\frontmatter@RRAPformat{\produce@RRAP{*#1\href{mailto:#2}{#2}}}\frontmatter@RRAPformat}
    {}{}
}%
\makeatother

\makeatletter
\patchcmd{\@bibdataout@aip}
{aip41Control} {aip41Control,author="48"} {}{}
\makeatother

\usepackage[immediate]{silence}
\usepackage[hidelinks]{hyperref}
\usepackage{cleveref}
\usepackage{xcolor}
\usepackage{placeins}

\crefname{equation}{Eq.}{Eqs.}
\crefname{figure}{Fig.}{Figs.}
\crefname{section}{Sec.}{Secs.}
\crefname{table}{Table}{Tables}

\newcommand{\Kn}{\mathrm{Kn}}                           
\newcommand{\Req}{r_{\mathrm{eq}}}                      
\newcommand{\Tcal}{\mathcal{T}}                         
\newcommand{\C}{C}
\newcommand{\CK}{C_{\mathrm{K}}}                        
\newcommand{\CB}{C_{\mathrm{B}}}                        
\newcommand{\CBK}{C_{\mathrm{BK}}}                      
\newcommand{\CBKB}{C_{\mathrm{BK\text{-}B}}}            
\newcommand{\Csur}{C_{\mathrm{sur}}}                    
\newcommand{\Corif}{C_{\mathrm{o}}}                     
\newcommand{\TB}{\Tcal_{\mathrm{B}}}                    
\newcommand{\TK}{\Tcal_{\mathrm{K}}}                    
\newcommand{\aBK}{\alpha_{\mathrm{BK}}}                 
\newcommand{\azero}{\alpha_{0}}                         
\newcommand{\GamB}{\Gamma_{\mathrm{B}}}                 
\newcommand{\Sfactor}{\mathcal{S}}                      
\newcommand{\SobolFirst}{\mathcal{I}_{i}^{(1)}}         
\newcommand{\SobolTotal}{\mathcal{I}_{i}^{(T)}}         
\newcommand{\Ns}{N_{\mathrm{s}}}                        

\newcommand{\nTotalDsmcStudyRecords}{27\,640}          
\newcommand{\nPrimaryDsmcRecords}{26\,400}             

\newcommand{\nTrainingDsmcRecords}{21\,120}            
\newcommand{\nHeldOutTestRecords}{5\,280}              
\newcommand{\trainingFractionPercent}{80}              
\newcommand{\heldOutTestFractionPercent}{20}           

\newcommand{\nRegularPolygonInterpolationRecords}{1\,000} 
\newcommand{\nIrregularPolygonInterpolationRecords}{240} 

\newcommand{\surrogateMapeHeldOutTest}{0.34}           
\newcommand{\surrogateMapeRegularPolygonInterpolation}{1.38} 
\newcommand{\surrogateMapeIrregularPolygonInterpolation}{0.95} 

\newcommand{\sobolTotalLogEta}{0.884}                  
\newcommand{\sobolTotalSigma}{0.28}                    
\newcommand{\sobolTotalLogKn}{0.00357}                 
\newcommand{\sobolTotalShapeFactor}{0.00177}           

\newcommand{\bkbMapeFreeMolecularEtaTen}{1.9}          
\newcommand{\bkbMapeFreeMolecularEtaHundred}{1.0}      
\newcommand{\bkbMapeTransitionEtaTen}{4.8}             
\newcommand{\bkbMapeTransitionEtaHundred}{3.5}         

\newcommand{\specShapeSpreadBoundPct}{2} 
\newcommand{\diffTriCircleSlipDeficitPct}{25.8} 
\newcommand{\diffTriCircleTransitionMeanDeficitPct}{13.0} 
\newcommand{\diffTriCircleFreeMolMeanDeficitPct}{5.2} 

\begin{document}
    \title[A data-driven surrogate for rarefied-gas conductance]
    {A data-driven surrogate for rarefied-gas conductance in finite tubes with varying cross-sectional shape and
    gas--surface accommodation}

    \author{Wontae Lee}
    \email{Wontae.Lee@iws.uni-stuttgart.de}
    \affiliation{Institute for Modelling Hydraulic and Environmental Systems\\
    University of Stuttgart, Stuttgart, Germany}

    \author{Rebecca Kohlhaas}
    \affiliation{Institute for Modelling Hydraulic and Environmental Systems\\
    University of Stuttgart, Stuttgart, Germany}

    \author{Marcel Pfeiffer}
    \affiliation{The Institute of Space Systems\\
    University of Stuttgart, Stuttgart, Germany}

    \author{Bernd Flemisch}
    \affiliation{Institute for Modelling Hydraulic and Environmental Systems\\
    University of Stuttgart, Stuttgart, Germany}

    \author{Martin Schneider}
    \affiliation{Institute for Modelling Hydraulic and Environmental Systems\\
    University of Stuttgart, Stuttgart, Germany}

    \date{\today}

    \begin{abstract}

        The conductance of tubes influences the effective pumping speed and attainable base pressure of vacuum
        systems and is important in microfluidics, nanofluidics, and porous-media transport. It depends jointly
        and nonlinearly on four parameters: the Knudsen number $\Kn$, the gas--surface accommodation coefficient
        $\sigma$, the reduced length $\eta$, and the cross-sectional shape. Existing closed-form models capture
        subsets of this parameter space, limiting their ability to represent the nonlinear interactions among
        these parameters. The Knudsen and Berman expressions describe the free-molecular limit, whereas the
        Beskok--Karniadakis (BK) model spans rarefaction regimes under a long-tube assumption. Recent BK-based
        models introduce additional viscous dissipation at the tube ends to reduce the conductance
        overestimation associated with the long-tube assumption. In the free-molecular regime, however,
        intermolecular collisions are negligible and transport is governed by molecular trajectories and wall
        reflections. A viscous description is therefore insufficient to represent the finite-length transmission
        in this limit. To address this limitation, we develop the BK-B model by anchoring the BK formulation to
        Berman's finite-length transmission and incorporating an orifice-based entry correction. Direct
        simulation Monte Carlo (DSMC) data reveal nonlinear interactions among $\Kn$, $\sigma$, $\eta$, and
        cross-sectional shape. These interactions make it difficult to extend the BK-B baseline beyond fully
        diffuse circular tubes through separate corrections for individual parameters. We therefore
        develop an arbitrary polynomial chaos expansion surrogate trained on DSMC data to represent the coupled
        parameter effects on conductance. The surrogate provides a unified model across the evaluated flow
        conditions and geometries, including regular and irregular cross-sections excluded from training.
    \end{abstract}

    \maketitle

    \section{Introduction}\label{sec:intro}

    The conductance of tubes in rarefied-gas systems is a fundamental quantity in vacuum technology because it relates
    gas throughput to pressure difference and thereby influences the effective pumping speed and attainable base
    pressure. It is also relevant to microelectromechanical systems, microfluidics, nanofluidics, and transport in
    porous media. For a tube, conductance depends on both geometry and gas state. In the free-molecular regime, it is
    commonly expressed in terms of the dimensionless transmission probability, or Clausing factor, defined as the
    fraction of the molecular flux entering the tube that exits at the downstream end \cite{vanessen1976,venema1973}.

    This study considers four controlling input parameters: the Knudsen number $\Kn$, the gas--surface accommodation
    coefficient $\sigma$, the reduced length $\eta$, and the cross-sectional shape. The Knudsen number $\Kn$ quantifies
    rarefaction and governs the shift among the slip, transition, and free-molecular regimes \cite{beskok1999}. The
    accommodation coefficient $\sigma$ characterizes gas--surface interaction, with $\sigma=0$ and $\sigma=1$
    corresponding to fully specular and fully diffuse reflection, respectively \cite{maxwell1879}. The reduced length
    $\eta$ represents finite-length effects. The cross-sectional shape modifies the conductance even at fixed area.
    Equal-area tubes with circular and regular-polygon cross-sections yield similar, but not identical, free-molecular
    conductances \cite{li2013}.
    These effects are coupled rather than separable. In particular, differences among
    cross-sections are negligible for fully specular walls but become increasingly pronounced as the diffuse-reflection
    component grows. Predicting conductance across the full parameter space therefore requires the four input
    parameters and their interactions to be treated jointly.

    Established analytical models describe complementary subsets of the four-parameter problem outlined above. The
    Beskok--Karniadakis (BK) model \cite{beskok1999} spans the slip, transition, and free-molecular regimes, but the
    circular-tube formulation adopted here assumes fully diffuse walls and approaches the Knudsen long-tube limit as
    $\Kn\to\infty$. Consequently, as the reduced length decreases and end effects become increasingly significant, the
    BK model overestimates the free-molecular conductance of finite tubes. Civan~\cite{Civan2010} subsequently employed
    a BK-type rarefaction correction in an apparent-permeability correlation for tight porous media. Later studies
    extended BK-based descriptions to account explicitly for end effects in finite-length transport. Zhao et
    al.~\cite{Zhao2020} represented end effects as additional viscous dissipation associated with streamline bending and
    validated the resulting model against lattice Boltzmann simulations of two-dimensional finite channels and
    nanoporous media.
    In a recent study, Chen and Peng~\cite{Chen2024} incorporated a related end-effect
    pressure-loss correction into a finite circular-pore model. These extensions improve the description of finite-length
    transport, but represent end effects through viscous dissipation.

    In the free-molecular limit, however, intermolecular collisions become negligible, and such a viscous
    description no longer represents the dominant transport physics. Clausing described free-molecular transport
    through finite tubes using an integral equation based on molecular trajectories and diffuse wall reflections
    \cite{clausing1932}. DeMarcus used a variational method to obtain upper bounds on the transmission
    probability \cite{demarcus1957}. Berman evaluated the integrals in DeMarcus's formulation to obtain an
    explicit approximation for finite-length molecular transmission through a fully diffuse circular tube
    \cite{berman1965}.

    To address both the BK long-tube approximation and the limitations of viscous end-effect corrections in the
    free-molecular regime, we introduce two modifications. First, the Knudsen long-tube free-molecular anchor is
    replaced by Berman's finite-length transmission, thereby recovering the Berman free-molecular approximation
    for fully diffuse circular tubes at finite reduced length. Second, an orifice-based entry factor is applied
    to the pressure-driven contribution to regularize its short-tube behavior and prevent the transmission from
    diverging as the reduced length decreases. The resulting formulation is hereafter referred to as the
    Berman-anchored Beskok--Karniadakis (BK-B) model. The BK-B model is adopted as the analytical baseline in
    this work; however, its Berman free-molecular anchor does not account for partially specular reflection.
    Smoluchowski introduced the correction factor $(2-\sigma)/\sigma$ for mixed diffuse and specular reflection
    under a long-tube assumption \cite{smoluchowski1910}, but this factor diverges as $\sigma\to0$. Berman's and
    Smoluchowski's free-molecular descriptions, however, become inadequate as intermolecular interactions
    increase toward the transition and slip regimes. BK-B remains restricted to fully diffuse circular tubes and
    therefore does not represent variations in gas--surface accommodation, cross-sectional shape, or their
    coupling. The nonlinear interactions among rarefaction, gas--surface accommodation, reduced length, and
    cross-sectional shape make extensions through separate corrections for individual parameters difficult.
    These coupled dependencies and the limitations of existing models motivate the kinetic analysis and
    surrogate model developed below, which allow for such extensions and capture the interactions within
    a single model.

    Across the transition and free-molecular regimes, continuum descriptions become inadequate and the gas must be
    treated kinetically through the Boltzmann equation, which describes the evolution of the molecular velocity
    distribution under free streaming and binary collisions \cite{bird1994}. The six-dimensional phase space, together
    with the nonlinear collision operator, generally precludes closed-form solutions except in simplified asymptotic
    limits \cite{cercignani1988}. Direct simulation Monte Carlo (DSMC) is therefore a standard computational approach
    for these regimes \cite{bird1994} and has been widely applied to micro- and nanoscale flows through channels and
    ducts of various cross-sections
    \cite{10.1115/1.2354525,10.1115/1.3139105,alexeenko2005reconsideration,white2013dsmc}. More generally, DSMC can be
    applied across all flow regimes within the same kinetic framework, making it particularly useful when the local
    rarefaction level varies across a domain and multiple flow regimes coexist. This advantage, however, comes with
    increasing computational cost when such a multiregime domain becomes large and geometrically complex, because the
    relevant geometric and kinetic scales must be resolved throughout the domain. The slow, near-equilibrium flows
    typical of microchannels produce low signal-to-noise ratios in sampled macroscopic quantities, requiring large
    particle populations and long averaging times for convergence \cite{homolle2007low}. The resulting computational
    burden motivates the use of a surrogate model to reproduce the DSMC-derived conductance across the four-dimensional
    input space without requiring repeated DSMC simulations for every parameter combination.

    Within the sampled parameter domain, this work constructs a data-driven representation of the conductance
    $\C(\Kn,\sigma,\eta,\Sfactor)$, where cross-sectional geometry is represented by the
    normalized-perimeter descriptor $\Sfactor$ (\cref{subsubsec:shape_descriptor}). \cref{sec:background} defines
    conductance and transmission, reviews the free-molecular and continuum-to-rarefied analytical references,
    discusses the limitations of recent viscous end-effect corrections in the free-molecular regime,
    where entrance effects and transport within the tube are difficult to treat independently, and
    develops BK-B as a finite-length baseline for fully diffuse circular tubes. \cref{sec:dsmc} describes the
    computational domain and simulation conditions before examining the effects of reduced length, gas--surface
    accommodation, and cross-sectional shape.
    \cref{sec:surrogate} presents the training, held-out, and geometry-interpolation sets and defines the dimensionless
    input representation and normalized-perimeter descriptor. It then constructs the sparse Bayesian aPCE surrogate,
    evaluates its predictive accuracy for the held-out, regular-polygon, and irregular-polygon sets, and analyzes the
    global sensitivity of dimensional conductance.

    \section{Analytical conductance models}\label{sec:background}

    This section defines the conductance and summarizes the analytical models used as limiting references before
    introducing the BK-B baseline. It also clarifies which portions of the four-dimensional parameter space each model
    represents and where its assumptions cease to be adequate.

    \subsection{Conductance and transmission}\label{subsec:def}

    All cross-sections share a common area $A$. Rarefaction is measured against the radius of the equal-area circle,
    $\Req=\sqrt{A/\pi}$, which reduces to the physical radius for a circular tube. At the mean pressure $\bar
    p=(p_{\mathrm{in}}+p_{\mathrm{out}})/2$, the viscosity-based mean free path is
    \begin{equation}\label{eq:mfp}
        \lambda(\bar p)=\frac{\mu_0}{\bar p}\sqrt{\frac{\pi RT}{2}},
    \end{equation}
    where $\mu_0$ is the dynamic viscosity and $R$ is the specific gas constant. The Knudsen number and the reduced
    length are then
    \begin{equation}\label{eq:dimless}
        \Kn=\frac{\lambda(\bar p)}{\Req},\qquad \eta=\frac{L}{\Req},
    \end{equation}
    where $L$ is the tube length. The outlet is evacuated, $p_{\mathrm{out}}=0$, throughout. The range sampled here does
    not reach the continuum limit, so three regimes suffice: slip ($\Kn\le0.1$), transition ($0.1<\Kn\le10$), and
    free-molecular ($\Kn>10$). The gas--surface interaction is described by the accommodation coefficient $\sigma$,
    ranging from $\sigma=0$ (specular) to $\sigma=1$ (fully diffuse), while the cross-sectional geometry is represented
    by the scalar shape descriptor $\Sfactor$ defined in \cref{subsubsec:shape_descriptor}.

    Transport through a single tube is characterized by its mass-flow conductance $C$, the mass flow rate $\dot m$ it
    carries per unit pressure difference,
    \begin{equation}\label{eq:cdef}
        \dot m=C\,\Delta p,\qquad \Delta p=p_{\mathrm{in}}-p_{\mathrm{out}}.
    \end{equation}
    Each model below yields a mass flow rate, from which the conductance follows through \cref{eq:cdef}. The reference
    is a thin orifice of the same area, which transmits every entering molecule. With the mean thermal speed $\bar
    v=\sqrt{8k_{B}T/\pi m}$, where $k_{B}$ is the Boltzmann constant, $T$ the temperature, and $m$ the molecular mass,
    the one-sided flux of a gas at number density $n$ through a plane aperture is $\tfrac14 n\bar v A$, and the orifice
    carries $\dot m_{\mathrm{o}}=\tfrac14 m n\bar v A$. With $\Delta p=n k_{B}T$, \cref{eq:cdef} gives the orifice
    mass-flow conductance
    \begin{equation}\label{eq:corif}
        \Corif=\frac{m\,\bar v\,A}{4\,k_{B}T}.
    \end{equation}
    Normalizing a conductance by $\Corif$ defines the dimensionless transmission
    \begin{equation}\label{eq:Tdef}
        \Tcal=\frac{C}{\Corif}=\Tcal(\Kn,\sigma,\eta,\Sfactor).
    \end{equation}
    In the free-molecular limit, $\Tcal=1$ for a zero-length aperture and approaches unity for any straight tube with
    fully specular walls. At finite $\Kn$, intermolecular collisions introduce an additional length dependence, while
    increasing the diffuse component of wall reflection further reduces the transmission. The conductance $C$ is the
    primary quantity throughout; the transmission $\Tcal$ provides the scale-free representation used for analytical
    comparisons and as the surrogate target.

    \subsection{Free-molecular limits: Knudsen and Berman}\label{subsec:fm}

\begin{figure*}[p]
        \centering
        \includegraphics[width=17cm,height=21.1cm,keepaspectratio]{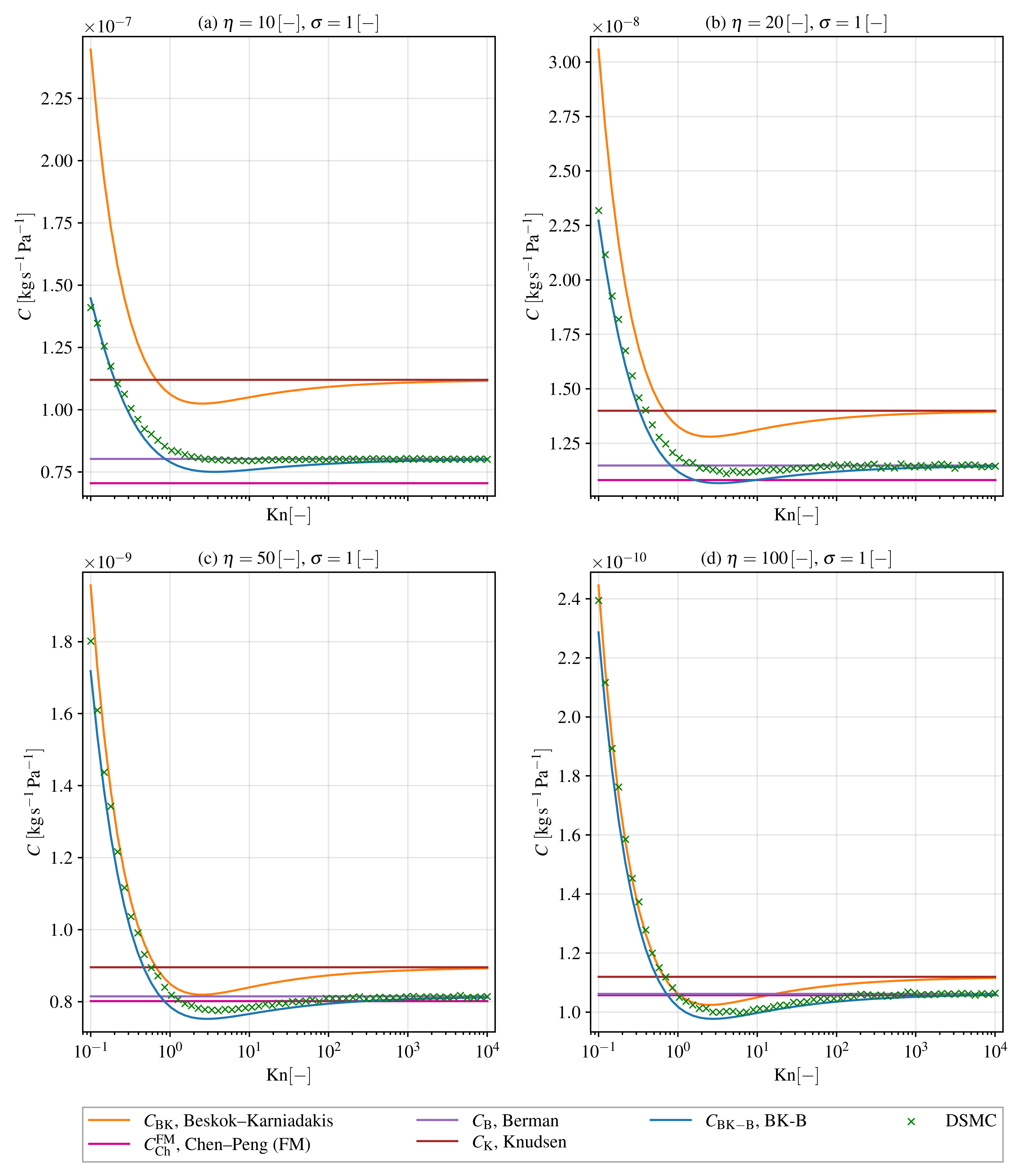}
        \caption{
            Analytical conductance models and DSMC data for finite circular tubes.
            Conductance $C$ versus  $\Kn$ for the diffuse ($\sigma=1$)
            circular tube at reduced lengths (a)~$\eta=10$, (b)~$20$, (c)~$50$, and (d)~$100$.
            Crosses denote DSMC data; curves denote the
            BK-B conductance $\CBKB$ of \cref{eq:bkb}, the original
            Beskok--Karniadakis conductance $\CBK$ of \cref{eq:bk}, the molecular reference
            $C_{\mathrm{Ch}}^{\mathrm{FM}}$ corresponding to \cref{eq:chen_molecular_limit} with Knudsen
            flow as the bulk-flow reference, and the Knudsen and Berman reference conductances $\CK$
            and $\CB$ defined in \cref{subsec:fm}.
            \label{fig:analytical_comparison}\label{fig:reduced_length}\label{fig:bkb}}
    \end{figure*}

    In the free-molecular limit, intermolecular collisions are negligible compared with molecule--surface collisions,
    and the diffuse ($\sigma=1$) transmission of a circular tube depends only on $\eta$. The long-tube asymptote is
    Knudsen's \cite{knudsen1909}
    \begin{equation}\label{eq:wk}
        \TK(\eta)=\frac{8}{3\eta},
    \end{equation}
    which captures the inverse dependence of transmission on reduced length in the long-tube limit but neglects entrance
    and exit effects that become important at finite reduced length. Berman's closed form incorporates these
    finite-length effects \cite{berman1965}:
    \begin{equation}\label{eq:berman}
        \begin{aligned}
            \TB(\eta)=\,&1+\frac{\eta^2}{4}-\frac{\eta\sqrt{\eta^2+4}}{4}\\
            &-\frac{\big[(8-\eta^2)\sqrt{\eta^2+4}+\eta^3-16\big]^2}
            {72\,\eta\sqrt{\eta^2+4}-288\,\operatorname{arcsinh}(\eta/2)},\qquad \eta>0.
        \end{aligned}
    \end{equation}
    This expression is a variational upper-bound approximation that reduces to \cref{eq:wk} as $\eta\to\infty$. Against
    numerically converged solutions, its error is below $0.1\%$ \cite{vanessen1976}. At finite $\eta$ the Knudsen
    asymptote lies above the Berman value, and the gap widens as the reduced length decreases, as illustrated by the
    increasing separation between the free-molecular reference plateaus in
    \cref{fig:analytical_comparison}. Through \cref{eq:Tdef} the two transmissions define the
    free-molecular conductances $\CK=\TK\Corif$ and $\CB=\TB\Corif$, the long-tube and finite-length references used
    below.

    \subsection[Hagen--Poiseuille flow]{\texorpdfstring{%
        Hagen--Poiseuille flow}{Hagen--Poiseuille flow}}\label{subsec:hp}

    The Hagen--Poiseuille (HP) mass flow rate is obtained from its volumetric flow rate as
    \begin{equation}\label{eq:mhp}
        \dot m_{\mathrm{HP}}=\bar\rho Q_{\mathrm{HP}},\qquad
        Q_{\mathrm{HP}}=\frac{\pi\Req^4}{8\mu_0L}\Delta p.
    \end{equation}
    Here $\bar\rho=\bar p/(RT)$ is the ideal-gas density at the mean pressure. For the evacuated outlet, normalization
    by the orifice mass flow rate using \cref{eq:mfp} gives
    \begin{equation}\label{eq:thp}
        \begin{aligned}
            \Tcal_{\mathrm{HP}}
            &=\frac{\dot m_{\mathrm{HP}}}{\dot m_{\mathrm{o}}}
            =\frac{\Req^2\bar p}{2\mu_0L\bar v}\\
            &=\frac{\pi\Req^2}{8L\lambda(\bar p)}
            =\frac{\pi}{8\eta\Kn},\qquad
            \Kn>0,\ \eta>0.
        \end{aligned}
    \end{equation}

    \subsection{The Beskok--Karniadakis model and its free-molecular limit}\label{subsec:bk}

    Away from the free-molecular limit a model must interpolate from the free-molecular plateau, through the transition
    regime in which the Knudsen minimum occurs \cite{knudsen1909}, down to the pressure-driven slip regime. The
    Beskok--Karniadakis model \cite{beskok1999} provides that interpolation in closed form by combining a
    velocity-slip factor $f_{\mathrm{slip}}(\Kn)$ with a rarefaction factor:
    \begin{equation}\label{eq:fkn}
        \begin{aligned}
            f_{\mathrm{slip}}(\Kn)&{}=1+\frac{4\,\Kn}{1-b\,\Kn},\\
            f_{\Kn}(\alpha)&=\big(1+\alpha\Kn\big)f_{\mathrm{slip}}(\Kn),\\
            \aBK&=\frac{2\azero}{\pi}\arctan\!\big(a_1\Kn^{\,\beta}\big),\\
            \azero&=\frac{64}{3\pi\,(1-4/b)},
        \end{aligned}
    \end{equation}
    Here, $(a_1,\beta)=(4.0,0.4)$ are empirical constants, and the general slip
    coefficient is fixed at $b=-1$ by the linearized Boltzmann solution \cite{beskok1999}.
    The coefficient $\aBK$ rises from zero in the continuum limit to the anchor $\azero$, which is fixed by matching the
    model to the theoretical free-molecular mass flow rate; for the circular tube at $b=-1$, it takes the value
    $\azero=64/(15\pi)\approx1.358$ \cite{beskok1999}. Applying this correction to the HP mass flow rate in
    \cref{eq:mhp} gives
    \begin{equation}\label{eq:mbk}
        \dot m_{\mathrm{BK}}=\dot m_{\mathrm{HP}}f_{\Kn}(\aBK).
    \end{equation}
    The conductance then follows from \cref{eq:cdef,eq:mbk}:
    \begin{equation}\label{eq:bk}
        \CBK=\frac{\dot m_{\mathrm{BK}}}{\Delta p}.
    \end{equation}

    Because $\azero$ is anchored to the long-tube free-molecular mass flow rate, the model inherits that asymptote at
    every reduced length, $\CBK\to\CK$ as $\Kn\to\infty$. Its free-molecular plateau then exceeds the finite-tube value
    by the margin between $\TK$ and $\TB$ of \cref{subsec:fm}. In  \cref{fig:analytical_comparison} the
    plateau of $\CBK$ settles on the Knudsen reference at $\eta=10,20,50,100$ and lies above the Berman value.
    At fixed $\Kn$, the dependence $\Tcal_{\mathrm{HP}}\propto\eta^{-1}$ also makes the short-tube transmission
    diverge. Extending BK to finite tubes therefore requires both a finite-length free-molecular anchor and an
    entry correction.

    \subsection[Viscous end-effect correction]{\texorpdfstring{Viscous end-effect correction}{Viscous end-effect correction}}\label{subsec:viscous_end}

    Chen and Peng~\cite{Chen2024} describe flow within a finite circular tube using the BK model and treat
    the inlet and outlet through a separate viscous pressure loss. Combining these contributions gives
    their Eq.~(22), which in the present notation reads
    \begin{equation}\label{eq:chen_original}
        \begin{aligned}
            Q_{\mathrm{Ch}}={}&\frac{\pi r^4\Delta p}{8\mu L}
            \big[1+\alpha_{\mathrm{C}}(\Kn)\Kn\big]\\
            &\times\left[\left(1+\frac{4\Kn}{1+\Kn}\right)^{-1}
                       +\frac{3\pi r}{8L}\right]^{-1},
        \end{aligned}
    \end{equation}
    where Chen and Peng replace $\aBK$ in \cref{eq:fkn} with Civan's rarefaction
    coefficient~\cite{Civan2010},
    \begin{equation}\label{eq:chen_alpha}
        \alpha_{\mathrm{C}}(\Kn)
        =\frac{1.358}{1+0.1780\Kn^{-0.4348}}.
    \end{equation}

    We retain the form of \cref{eq:chen_original} with the radius-based definition of $\Kn$ in
    \cref{eq:dimless}. Chen and Peng instead use the diameter. The gas viscosity $\mu$ is taken
    as the common reference value $\mu_0$ used in the HP and BK models.

    Factoring out the BK-based volumetric flow rate $Q_{\mathrm{BK}}$ and using
    the slip factor $f_{\mathrm{slip}}$ in \cref{eq:fkn}, \cref{eq:chen_original} becomes
    \begin{equation}\label{eq:chen_flow}
        Q_{\mathrm{Ch}}=
        \frac{Q_{\mathrm{BK}}}
        {1+\dfrac{3\pi}{8\eta}f_{\mathrm{slip}}(\Kn)}.
    \end{equation}
    This form separates the intratube flow from the reduction due to viscous end effects.

    As $\Kn\to\infty$, $f_{\mathrm{slip}}\to5$ and the BK volumetric flow rate
    approaches the Knudsen value, $Q_{\mathrm{BK}}\to Q_{\mathrm{K}}$. Thus, \cref{eq:chen_flow} reduces to
    \begin{equation}\label{eq:chen_molecular_limit}
        Q_{\mathrm{Ch}}=Q_{\mathrm{K}}
        \left(1+\frac{15\pi}{8\eta}\right)^{-1}.
    \end{equation}
    The resulting length dependence does not reproduce Berman's finite-length molecular transmission
    in \cref{eq:berman}. The corresponding free-molecular conductance $C_{\mathrm{Ch}}^{\mathrm{FM}}$
    in \cref{fig:analytical_comparison} is calculated using \cref{eq:corif,eq:Tdef}. At $\eta=10$,
    where entry effects are pronounced, it lies below the Berman reference.

    \subsection{The Berman-anchored BK-B model}\label{subsec:bkb}

    To recover the finite-length free-molecular limit, we rescale the BK rarefaction coefficient using the
    Berman-to-Knudsen ratio from \cref{subsec:fm}:
    \begin{equation}\label{eq:abkb}
        \alpha_{\mathrm{BK\text{-}B}}
        =\GamB(\eta)\aBK,\qquad
        \GamB(\eta)=\frac{\TB(\eta)}{\TK(\eta)}.
    \end{equation}

    This rescaling leaves the short-tube divergence unchanged. We therefore regularize the
    pressure-driven contribution, including velocity slip, with an orifice-based entry resistance. For $\sigma=0$,
    specular reflection at prismatic walls preserves the axial molecular velocity, so return to the inlet requires
    intermolecular collisions. Accordingly, the circular and polygonal DSMC results exhibit similar $\Kn$
    dependence at each of $\eta=10$ and $100$ (\cref{fig:entry_transmission}). In the orifice limit, vanishing
    wall exposure motivates attributing entry losses primarily to intermolecular collisions even for fully diffuse walls.
    In planar evaporation into vacuum, collisions in the vapor can redirect molecules toward the
    evaporating surface \cite{anisimov1968}. To represent such collision-induced backscattering
    toward the tube inlet at low $\Kn$, we model the effective entry transmission with the
    empirical expression
    \begin{equation}\label{eq:entry_transmission}
        \Tcal_{\mathrm{ent}}(\Kn,\eta)=1-\frac{0.18}{1+\Kn/(1+\eta)}.
    \end{equation}
    At fixed $\eta$, this expression prescribes a limiting transmission of $0.82$ as $\Kn\to0$
    and approaches unity as $\Kn\to\infty$. We use this entry capacity in the correction factor
    \begin{equation}\label{eq:mhp_entry}
        E_{\mathrm{ent}}=\frac{1}{1+f_{\mathrm{slip}}(\Kn)\Tcal_{\mathrm{HP}}/\Tcal_{\mathrm{ent}}(\Kn,\eta)}.
    \end{equation}

    The resulting mass flow rate and conductance are
    \begin{align}
        \dot m_{\mathrm{BK\text{-}B}}
        &=\dot m_{\mathrm{HP}}f_{\Kn}(\alpha_{\mathrm{BK\text{-}B}})E_{\mathrm{ent}},\label{eq:mbkb}\\
        \CBKB&=\frac{\dot m_{\mathrm{BK\text{-}B}}}{\Delta p}.\label{eq:bkb}
    \end{align}
    Using the normalization in \cref{eq:Tdef}, we obtain
    \begin{equation}\label{eq:bkb_transmission_limits}
        \Tcal_{\mathrm{BK\text{-}B}}=\frac{[1+\GamB(\eta)\aBK\Kn]f_{\mathrm{slip}}(\Kn)}
        {8\eta\Kn/\pi+f_{\mathrm{slip}}(\Kn)/\Tcal_{\mathrm{ent}}(\Kn,\eta)}.
    \end{equation}

    At fixed $\eta>0$, BK-B recovers Berman's finite-length transmission $\TB(\eta)$ in the
    free-molecular limit $\Kn\to\infty$. As $\Kn\to0^+$, entry resistance dominates and the transmission
    approaches $0.82$. This value is prescribed by the entry-capacity model in \cref{eq:entry_transmission}.

    At fixed $\Kn>0$, the transmission approaches the entry capacity $\Tcal_{\mathrm{ent}}(\Kn,0)$ in the
    short-tube limit $\eta\to0^+$. In the long-tube limit $\eta\to\infty$, the entry correction becomes
    negligible and the original BK conductance is recovered, $\CBKB/\CBK\to1$. Taking $\eta\to0^+$ and
    $\Kn\to\infty$ together gives unit transmission, independently of the path of approach.

    The accuracy of BK-B depends on both the flow regime and the reduced length, as shown in
    \cref{fig:reduced_length}. For the fully diffuse circular tube ($\sigma=1$), its mean absolute percentage
    errors (MAPEs; \cref{eq:mape}) against the DSMC data over the sampled free-molecular regime are
    $\bkbMapeFreeMolecularEtaTen\%$ at $\eta=10$ and $\bkbMapeFreeMolecularEtaHundred\%$ at $\eta=100$. The
    corresponding transition-regime MAPEs increase to $\bkbMapeTransitionEtaTen\%$ and
    $\bkbMapeTransitionEtaHundred\%$, respectively.

    \subsection{Remaining inputs: gas--surface accommodation and shape}\label{subsec:acc}

    The analytical baseline does not represent the dependence on gas--surface accommodation or cross-sectional shape,
    nor the coupling between them. These effects are quantified using DSMC in \cref{sec:dsmc} and captured by the
    surrogate in \cref{sec:surrogate}.

    \section{DSMC database and parametric effects}\label{sec:dsmc}

    The reference database used to train the surrogate model and test its predictive performance was generated by direct
    simulation Monte Carlo \cite{bird1994} using the PICLas solver \cite{munz2014piclas,fasoulas2019piclas}. This
    section sets out the simulation conditions and then uses the database to show, one input at a time, how the
    conductance responds to reduced length, gas--surface accommodation, and cross-sectional shape.

    \subsection{Computational domain and conditions}\label{subsec:domain}

\begin{figure*}[p]
        \centering
        \includegraphics[width=17cm]{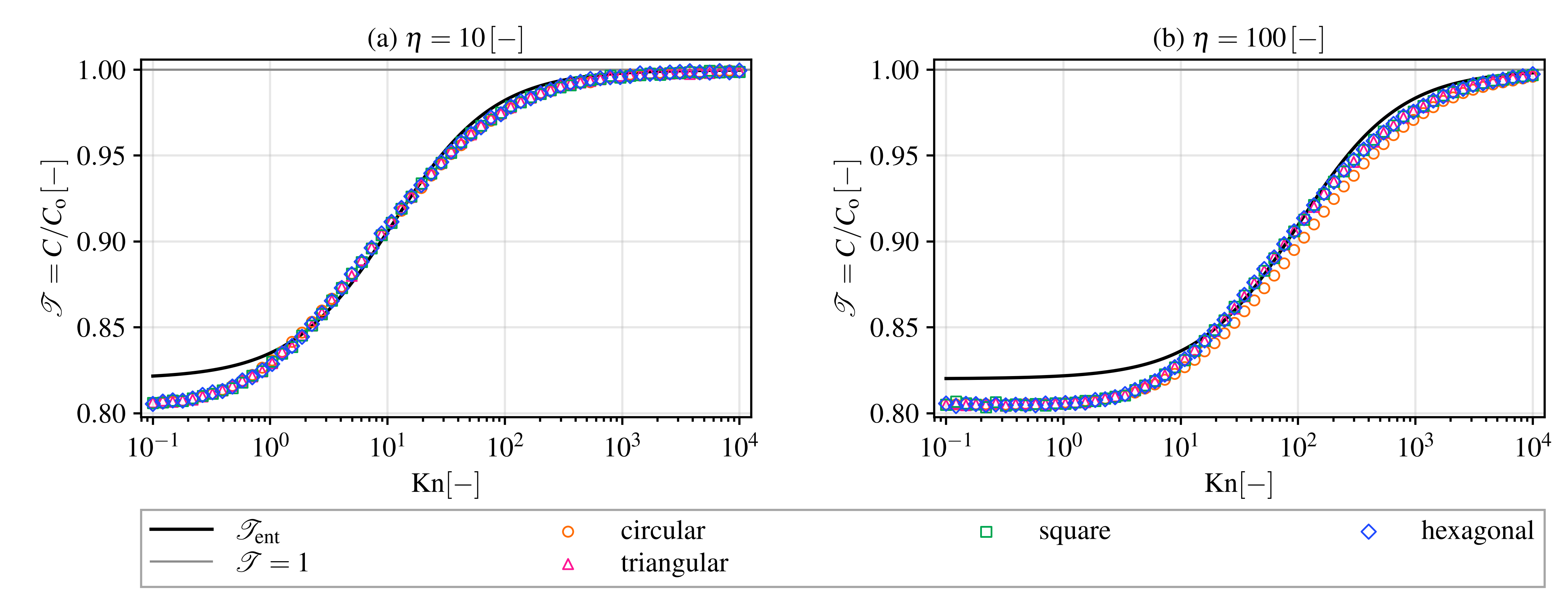}
        \caption{Effective entry transmission and DSMC transmission for fully specular tubes ($\sigma=0$) at
            (a)~$\eta=10$ and (b)~$\eta=100$. Markers show circular, triangular, square, and hexagonal cross-sections;
            the black curve denotes $\Tcal_{\mathrm{ent}}$ from \cref{eq:entry_transmission}, and the gray line denotes
            unit transmission. The normalization is $\Tcal=\C/\Corif$.\label{fig:entry_transmission}}
        \par\vspace{10pt}
        \includegraphics[width=17cm]{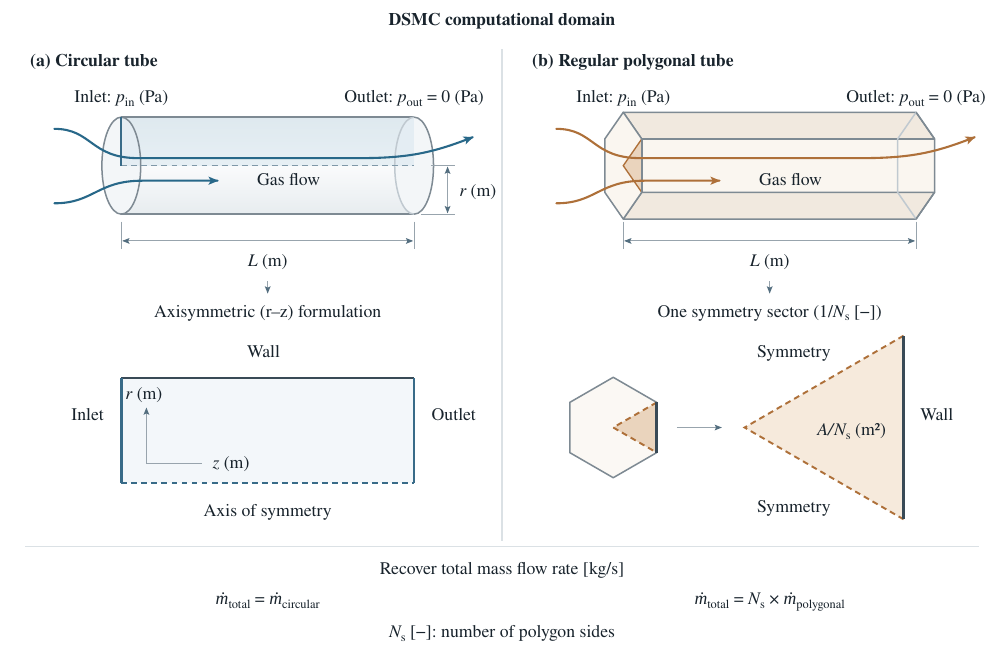}
        \caption{DSMC computational domain. (a)~The circular tube is treated in the axisymmetric radial--axial
            $(r$--$z)$ formulation about the centerline, of length $L$ and radius $r$, with a prescribed inlet
            pressure $p_{\mathrm{in}}$ and an evacuated outlet $p_{\mathrm{out}}=0$; the total mass flow rate is
            obtained directly from the simulation. (b)~A regular polygonal tube is reduced to a single symmetry
            sector ($1/\Ns$ of the full cross-section, with $\Ns$ the number of sides) bounded by symmetry planes
            and the wall, and the total mass flow rate is recovered as $\Ns$ times the sampled sector
            flow.\label{fig:domain}}
    \end{figure*}

    Prismatic tubes were simulated with four cross-sections, namely a circle and the regular triangle, square, and
    hexagon, each scaled to a common area $A$, so that the equal-area radius $\Req$ is the single length scale for
    $\eta$ and $\Kn$ (\cref{eq:dimless}). The working gas was nitrogen at $300\,\mathrm{K}$, and intermolecular
    collisions were modeled using the variable hard sphere (VHS) model. The tube length was held fixed at
    $0.1\,\mathrm{m}$, while the equal-area radius was varied from $0.001$ to $0.01\,\mathrm{m}$ in increments of
    $0.001\,\mathrm{m}$, yielding ten reduced lengths spanning $\eta\in[10,100]$. The inlet was prescribed by the number
    density, with the inlet pressure following from the ideal-gas law, and the outlet was a vacuum-outflow boundary,
    $p_{\mathrm{out}}=0$, so that $\Delta p=p_{\mathrm{in}}$. As shown in \cref{fig:domain}, the circular tubes used the
    axisymmetric formulation about the centerline, and the regular polygons were reduced to a single symmetry sector,
    specifically one of the $\Ns$ congruent sectors, where $\Ns$ denotes the number of polygon sides, with the tube mass
    flow rate reconstructed by multiplying the sampled sector flow by $\Ns$.

    Wall reflection was modeled using the extended Maxwellian gas--surface interaction model implemented in PICLas
    \cite{padilla2009assessment}, with the standard \texttt{reflective} wall boundary at a fixed temperature of
    $300\,\mathrm{K}$. Reflection is governed by two accommodation coefficients, one for momentum and the other for
    energy. These two were assigned a single common value $\sigma$, swept from $0$ (specular) to $1$ (diffuse) in
    increments of $0.1$, so that the single coefficient $\sigma$ of \cref{eq:Tdef} represents both and parameterizes the
    wall.

    The rarefaction was varied over $\Kn\in[10^{-1},10^{4}]$, covering the transition and free-molecular regimes and
    reaching the edge of the slip regime. For each case, the conductance was obtained from the outlet mass flow through
    \cref{eq:cdef}, together with the transmission $\Tcal$ of \cref{eq:Tdef}.

    \subsection{Effect of reduced length}\label{subsec:eff_eta}

\begin{figure*}[p]
        \centering
        \includegraphics[width=17cm]{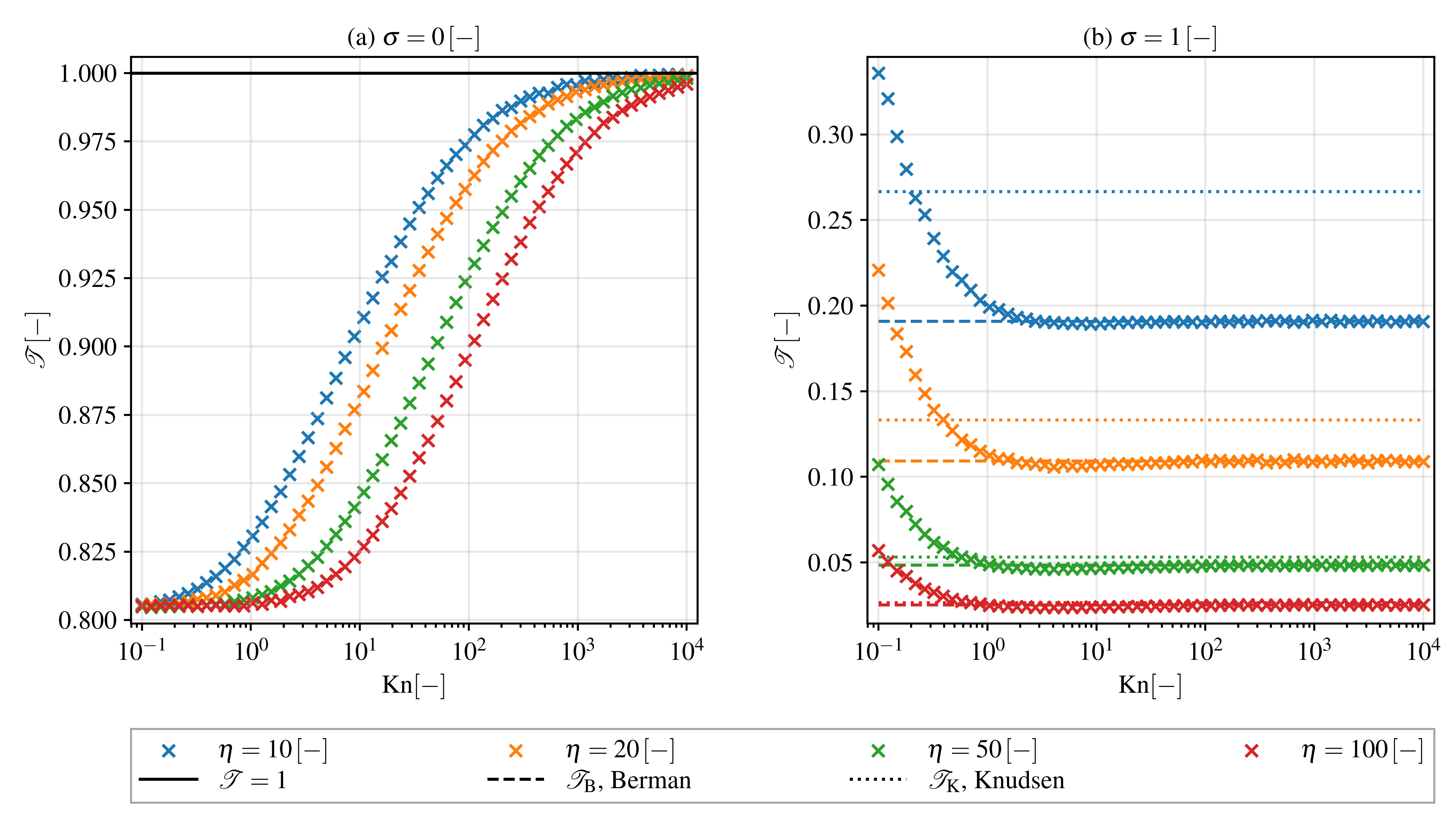}
        \caption{Effect of reduced length on conductance. Conductance normalized to the orifice, $\Tcal=C/\Corif$,
            versus $\Kn$ for the circular tube at $\eta=10,20,50,100$. Markers denote DSMC data. (a)~Specular walls
            ($\sigma=0$). (b)~Diffuse walls ($\sigma=1$); curves denote the finite-length Berman transmission $\TB$
            and Knudsen long-tube transmission $\TK$ for each $\eta$.\label{fig:eta_effect}}
    \end{figure*}

    The reduced length sets both the magnitude of the conductance and the size of the finite-length correction to the
    free-molecular limit. Because the tube length is fixed while the equal-area radius shrinks as $\eta$ grows, the
    area, and hence the orifice conductance $\Corif$ (\cref{eq:corif}), differs between reduced lengths; the four are
    therefore compared through the conductance normalized to the orifice, $\Tcal=C/\Corif$ (\cref{eq:Tdef}), which
    removes the size difference and leaves the curves directly comparable. \cref{fig:eta_effect} shows this normalized
    conductance against $\Kn$ at the two extremes of gas--surface accommodation. For specular walls (panel (a),
    $\sigma=0$), it approaches the orifice value ($\Tcal\to1$) in the free-molecular limit for every $\eta$, since a
    specular reflection preserves the axial motion and a collisionless molecule traverses the tube regardless of its
    length. As $\Kn$ decreases, intermolecular backscattering lowers the conductance below the orifice value, and this
    reduction grows with reduced length until the four curves merge at the lowest $\Kn$. For diffuse walls (panel (b),
    $\sigma=1$), the free-molecular plateau follows the finite-length Berman transmission $\TB$, not the Knudsen
    long-tube transmission $\TK$; the separation is largest at $\eta=10$ and closes as $\eta$ grows.

    \subsection{Effect of gas--surface accommodation}\label{subsec:eff_sigma}

    \begin{figure*}[p]
        \centering
        \includegraphics[width=17cm]{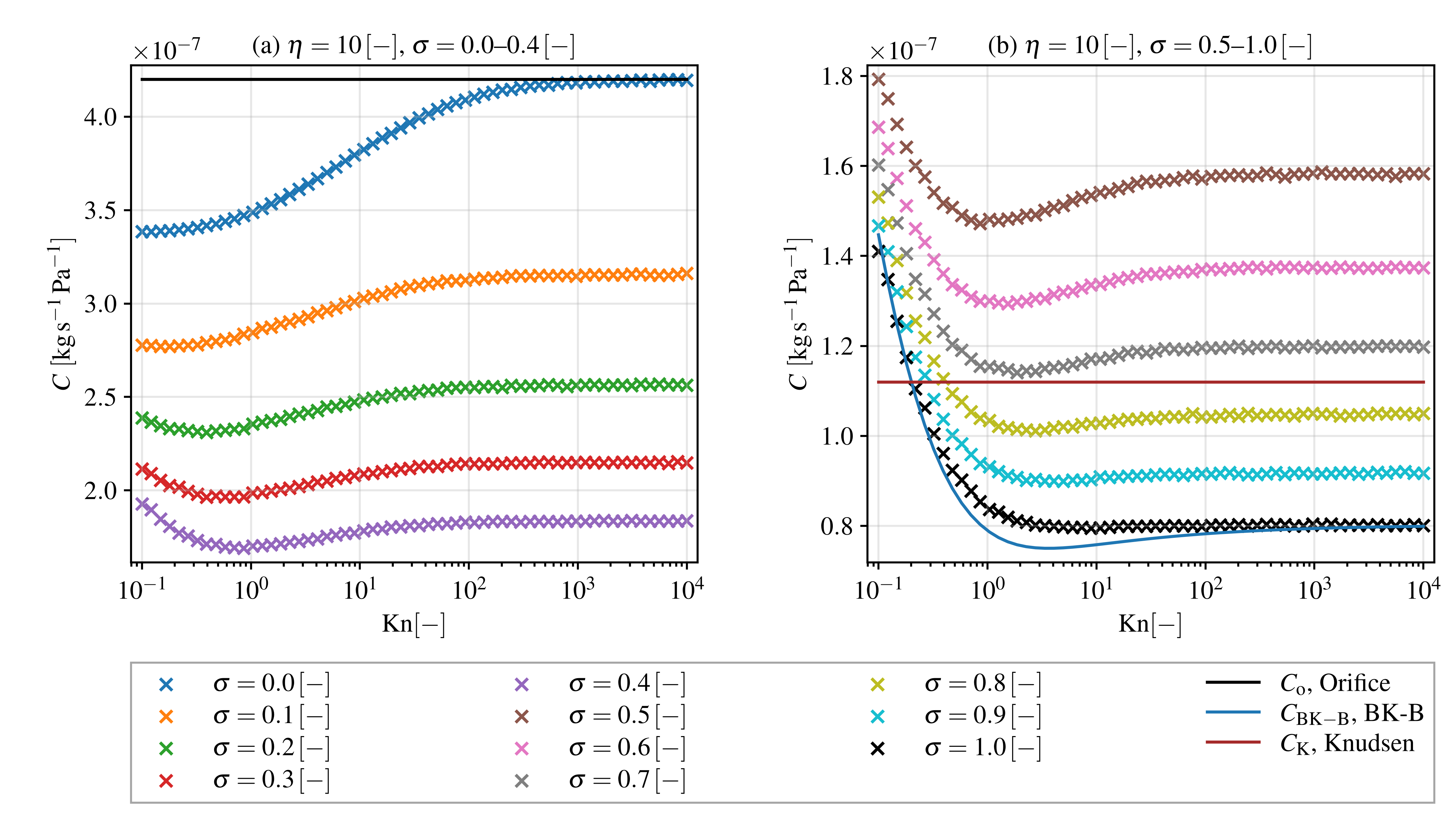}
        \caption{Effect of gas--surface accommodation on conductance. Conductance $C$ versus $\Kn$ for the circular tube
        at $\eta=10$ (DSMC, markers), grouped by accommodation coefficient: (a)~$\sigma=0.0$--$0.4$ against the
        unit-transmission orifice reference $\Corif$, and (b)~$\sigma=0.5$--$1.0$ against the fully diffuse
        BK-B reference $\CBKB$ of \cref{eq:bkb} and the Knudsen reference $\CK$ of
        \cref{subsec:fm}.\label{fig:acc_effect}}
    \end{figure*}

    The accommodation coefficient controls the conductance across the whole rarefaction range. \cref{fig:acc_effect}
    plots the conductance against $\Kn$ for the circular tube at $\eta=10$ as $\sigma$ is swept from $0$ to $1$ in steps
    of $0.1$. The conductance decreases monotonically as the walls become more diffuse: specular walls preserve axial
    momentum and allow molecules to progress, whereas diffuse walls re-emit molecules with a cosine distribution,
    impeding flow. The conductance differences among the sampled accommodation-coefficient values are large and persist
    from the free-molecular plateau into the transition regime to the sampled slip-regime boundary, so that $\sigma$ is
    a leading-order control on the conductance. The fully diffuse reference curves, the BK-B model and the Knudsen
    reference, describe only the $\sigma\to1$ limit of the family (panel (b)), and the strongly specular cases (panel
    (a)) lie above them.

    \subsection{Effect of cross-sectional shape}\label{subsec:eff_shape}

\begin{figure*}[p]
        \centering
        \includegraphics[width=17cm]{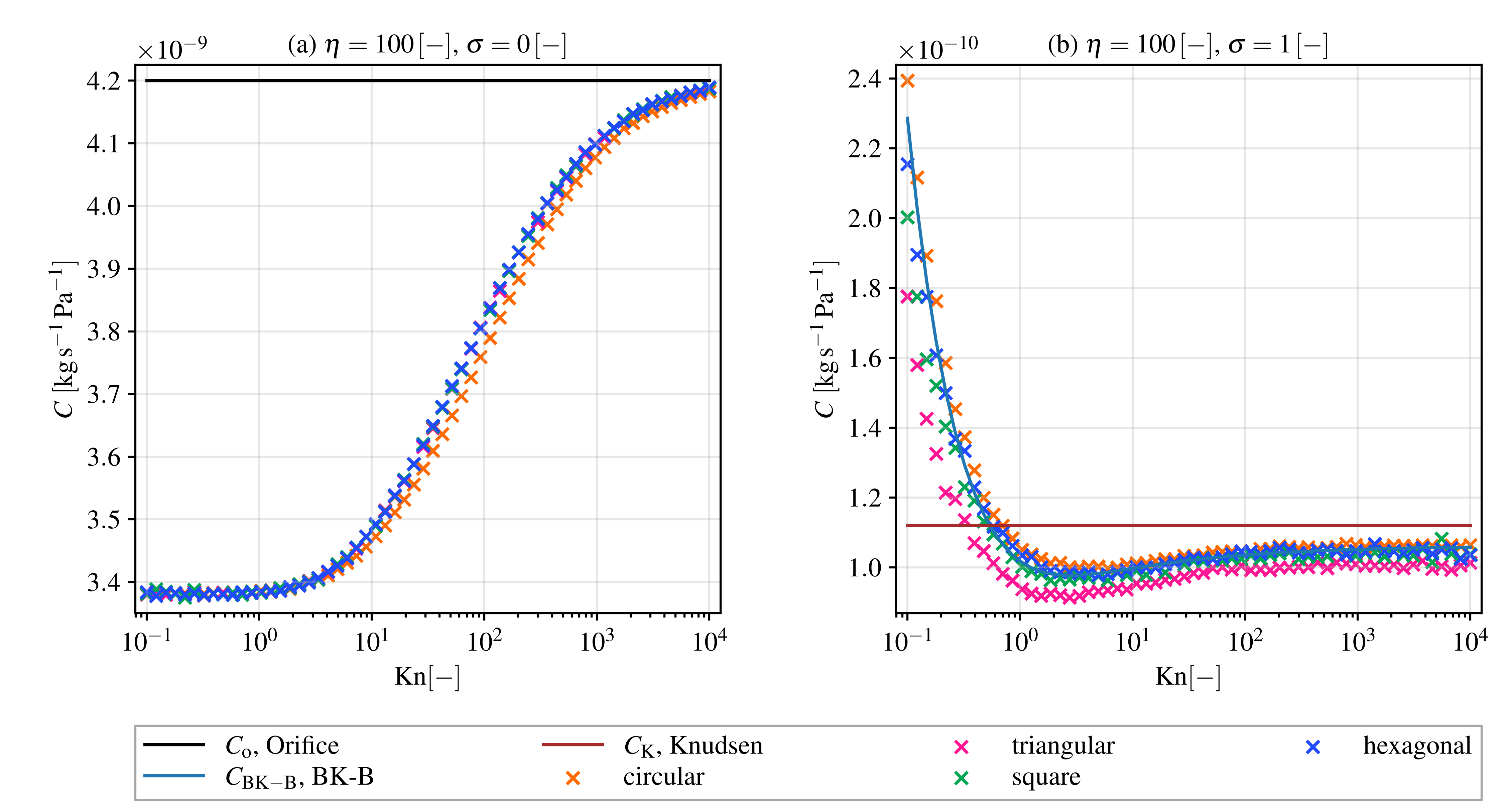}
        \caption{Effect of cross-sectional shape on conductance. Conductance $C$ versus $\Kn$ for the circular,
            triangular, square, and hexagonal cross-sections at equal area, $\eta=100$ (DSMC, markers).
            (a)~Specular walls ($\sigma=0$), with the unit-transmission reference $\Corif$. (b)~Diffuse walls
            ($\sigma=1$), with the BK-B reference $\CBKB$ of \cref{eq:bkb} and the Knudsen reference $\CK$ of
            \cref{subsec:fm} shown for the circle.
            \label{fig:shape_effect}}
    \end{figure*}

    \cref{fig:shape_effect} compares four equal-area cross-sections at $\eta=100$ for the two accommodation limits. For
    specular walls (panel (a), $\sigma=0$), the conductance differences among the four shapes are less than
    $\specShapeSpreadBoundPct\%$ over the sampled $\Kn$ range. For diffuse walls (panel (b), $\sigma=1$), the shape
    dependence becomes evident, with the triangle showing the largest deviation from the circle. The triangular-tube
    conductance is lower than the circular-tube value by $\diffTriCircleFreeMolMeanDeficitPct\%$ on average in the
    free-molecular regime and by $\diffTriCircleTransitionMeanDeficitPct\%$ on average in the transition regime; the
    difference reaches $\diffTriCircleSlipDeficitPct\%$ at the sampled slip-regime boundary. The dependence of this
    shape effect on both $\sigma$ and $\Kn$ is absent from the BK-B baseline, motivating the shape-aware surrogate
    developed next.

    \section{Surrogate model}\label{sec:surrogate}

    The analytical models of \cref{sec:background} represent the conductance only for limited combinations of inputs,
    and the BK-B baseline is restricted to fully diffuse circular tubes. An arbitrary polynomial chaos expansion (aPCE)
    surrogate \cite{oladyshkin2012,forrester2008} is therefore trained on the DSMC database to provide a single
    expression spanning all four inputs.

    \subsection{Dataset organization}\label{subsec:surrogate_data}

    The surrogate study uses $\nTotalDsmcStudyRecords$ DSMC records organized into a primary dataset and two separate
    geometry-interpolation sets. The primary dataset provides the records used for training and held-out testing,
    whereas the interpolation sets evaluate cross-sections that are absent from training.

    \subsubsection{Training and held-out test sets}\label{subsubsec:surrogate_split}
    The primary dataset contains $\nPrimaryDsmcRecords$ DSMC records generated under the conditions described in
    \cref{subsec:domain}. Of these, $\nTrainingDsmcRecords$ records ($\trainingFractionPercent\%$) were selected at
    random for training, and the remaining $\nHeldOutTestRecords$ records ($\heldOutTestFractionPercent\%$) were
    reserved as a held-out test set used only for predictive assessment.

    \subsubsection{Interpolation sets}\label{subsubsec:surrogate_interpolation}
    Two independently sampled DSMC interpolation sets use input values within the ranges described in
    \cref{subsec:domain}, while including values and cross-sectional geometries absent from the training data. Their
    computational geometries and boundary conditions follow the procedure in \cref{subsec:domain}: regular polygons use
    the symmetry-sector formulation described there, whereas irregular polygons are simulated as full three-dimensional
    domains without sector decomposition. The regular-polygon set contains $\nRegularPolygonInterpolationRecords$
    pentagonal, octagonal, and decagonal cases, whereas the irregular-polygon set contains
    $\nIrregularPolygonInterpolationRecords$ cases spanning irregular quadrilateral, pentagonal, hexagonal, heptagonal,
    and octagonal cross-sections.

    The irregular-polygon cross-sections were generated from regular $\Ns$-gons by perturbing the polar coordinates of
    their vertices. For vertex $i=0,\ldots,\Ns-1$, the polar angle was sampled as
    \begin{equation}\label{eq:irregular_angular_sampling}
        \theta_i=\frac{2\pi i}{\Ns}+\delta_i,
        \qquad \delta_i\sim\mathcal{U}(-0.18,0.18)\,\mathrm{rad},
    \end{equation}
    where $\mathcal{U}(a,b)$ denotes the uniform distribution on $[a,b]$. The dimensionless radial coordinate of vertex
    $i$, $\rho_i$, was then sampled about unity according to
    \begin{equation}\label{eq:irregular_radial_sampling}
        \rho_i\sim\mathcal{U}(0.72,1.28).
    \end{equation}
    The resulting polygon was then uniformly rescaled to the area $\pi\Req^2$ of the equal-area circle defined in
    \cref{subsec:def}. All retained irregular polygons were convex, and candidates whose normalized-perimeter shape
    descriptor defined in \cref{subsubsec:shape_descriptor} exceeded the range spanned by the training geometries in
    \cref{sec:dsmc} were excluded.

    Both sets are excluded from training and used only to assess predictions at input values and geometries not included
    in the training set.

    \begin{figure*}[p]
        \centering
        \includegraphics[width=17cm]{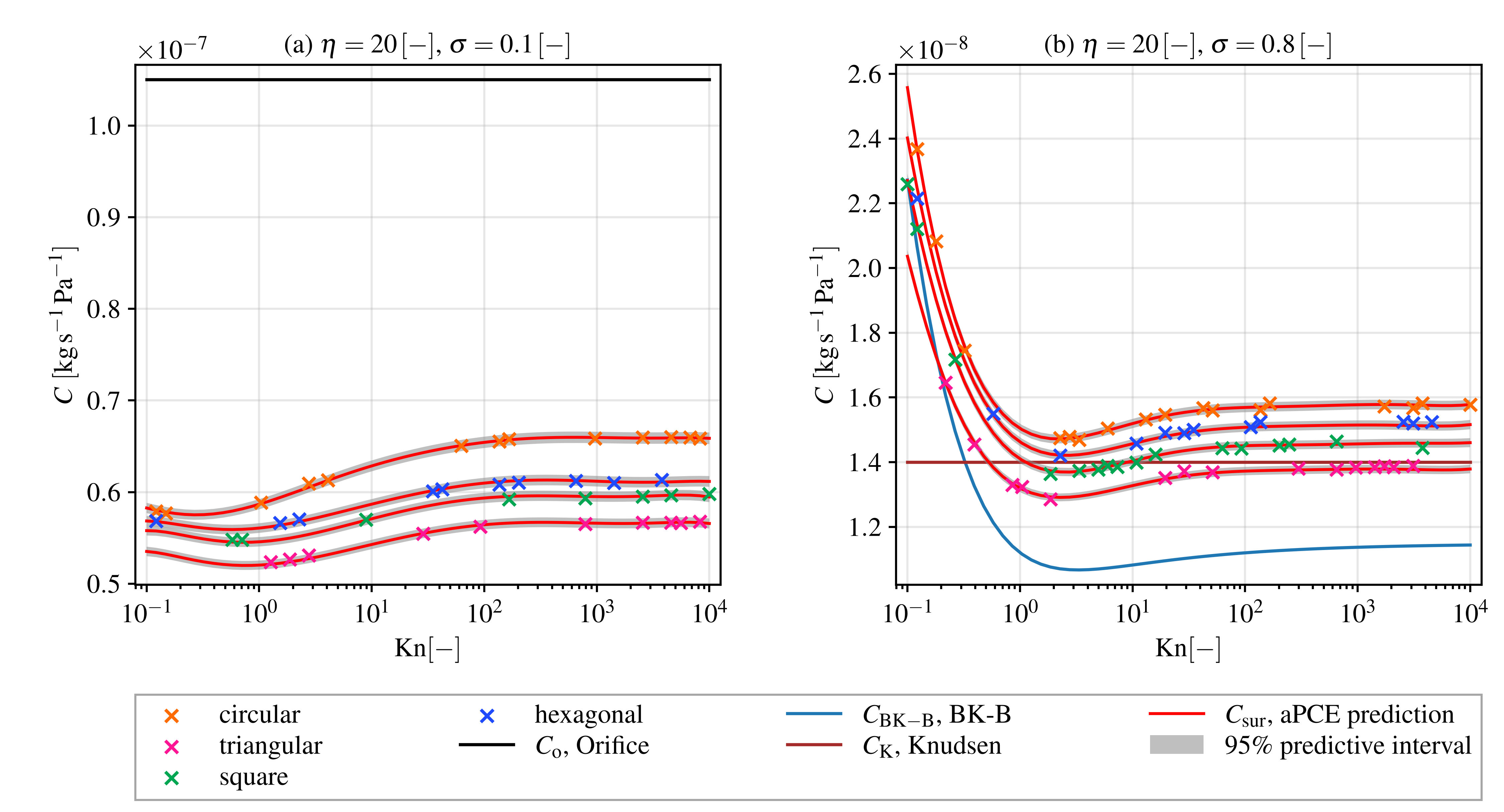}
        \caption{Surrogate predictions across gas--surface accommodation and shape. Conductance $C$ versus $\Kn$ at
        reduced length $\eta=20$, with the four cross-sections overlaid. Markers denote held-out DSMC data,
            curves denote the aPCE predictions $\Csur$ obtained from \cref{eq:apce}, and shaded bands denote
            central pointwise $95\%$ predictive intervals, obtained as $\widehat{y}\pm1.96s_y$ in
            $y=\log_{10}\Tcal$ space and transformed to conductance. (a)~$\sigma=0.1$, with the unit-transmission
            reference $\Corif$. (b)~$\sigma=0.8$, with the BK-B reference $\CBKB$ of \cref{eq:bkb} and the Knudsen
            reference $\CK$ of \cref{subsec:fm}.
            \label{fig:surrogate_pred}}
    \end{figure*}

    \subsection{Surrogate input representation}\label{subsec:surrogate_inputs}

    \subsubsection{Dimensionless input parameterization}\label{subsubsec:surrogate_input_vector}
    All four surrogate input parameters are dimensionless. The Knudsen number $\Kn$ and reduced length $\eta$ are the
    dimensionless ratios defined in \cref{eq:dimless}, $\sigma$ is the accommodation coefficient, and $\Sfactor$ is the
    normalized-perimeter shape descriptor defined below. The input vector is
    \begin{equation}\label{eq:xinput}
        \mathbf{x}=\bigl[\log_{10}\Kn,\;\log_{10}\eta,\;\sigma,\;\Sfactor\bigr]^{\mathrm{T}}.
    \end{equation}
    The broad ranges of $\Kn$ and $\eta$ are represented logarithmically, while $\sigma$ and $\Sfactor$ enter directly.
    The dimensionless prediction target is the logarithm of the orifice-normalized conductance defined in
    \cref{subsec:def}, $y=\log_{10}\Tcal=\log_{10}(C/\Corif)$. The dimensional conductance is recovered from a surrogate
    prediction $\widehat{y}$ through $\Csur=\Corif\,10^{\widehat{y}}$.

    \subsubsection{Normalized-perimeter shape descriptor}\label{subsubsec:shape_descriptor}
    Cross-sectional geometry enters the surrogate through the dimensionless normalized-perimeter descriptor
    \begin{equation}\label{eq:mink}
        \Sfactor(K)=\frac{P(K)}{2\sqrt{\pi A(K)}},
    \end{equation}
    where $A(K)$ and $P(K)$ are the area and perimeter of cross-section $K$. The denominator is the perimeter of a
    circle with the same area as $K$; hence, $\Sfactor=1$ for a circle and $\Sfactor>1$ for the polygonal cross-sections
    considered here. For a regular polygon with $\Ns$ sides, \cref{eq:mink} becomes
    \begin{equation}\label{eq:Spoly}
        \Sfactor_{\Ns}=\sqrt{\frac{\Ns\tan(\pi/\Ns)}{\pi}},
    \end{equation}
    which gives the following values for the training geometries: $\Sfactor_{3}\approx1.286$ (triangle),
    $\Sfactor_{4}\approx1.128$ (square), $\Sfactor_{6}\approx1.050$ (hexagon), and $\Sfactor=1$ (circle). The same
    expression is used for the regular-polygon interpolation geometries introduced in
    \cref{subsubsec:surrogate_interpolation}, giving $\Sfactor_{5}\approx1.075$ (pentagon), $\Sfactor_{8}\approx1.027$
    (octagon), and $\Sfactor_{10}\approx1.017$ (decagon). For the irregular-polygon interpolation geometries described
    in the same section, $\Sfactor$ is calculated separately for each cross-section from its measured area and perimeter
    using \cref{eq:mink}. Since $\Sfactor$ depends only on area and perimeter, different geometries can share the same
    value and cannot be distinguished through this descriptor alone. The demonstrated applicability of the surrogate is
    therefore limited to the sampled descriptor range and the polygonal geometries evaluated here; it is not a universal
    representation of arbitrary cross-sections.

    \subsection{aPCE surrogate}\label{subsec:surrogate_apce}

    The aPCE surrogate model expands $y$ in multivariate orthonormal polynomials \cite{oladyshkin2012},
    \begin{equation}\label{eq:apce}
        \widehat{y}(\mathbf{x})=\sum_{\boldsymbol{\alpha}\in\mathcal{A}_d}
        c_{\boldsymbol{\alpha}}\,\Psi_{\boldsymbol{\alpha}}(\mathbf{x}),
    \end{equation}
    where $\boldsymbol{\alpha}=(\alpha_1,\ldots,\alpha_4)$ is a multi-index, $c_{\boldsymbol{\alpha}}$ the expansion
    coefficients, and $\Psi_{\boldsymbol{\alpha}}=\prod_{i=1}^{4}\phi_{\alpha_i}^{(i)}(x_i)$ the tensor-product basis
    truncated by total degree, $\mathcal{A}_d=\{\boldsymbol{\alpha}:\sum_i\alpha_i\le d\}$. The univariate polynomial
    bases for $\log_{10}\Kn$, $\log_{10}\eta$, and $\sigma$ are constructed from their empirical distributions in the
    training set, whereas the basis for $\Sfactor$ is constructed from a uniform distribution over its observed training
    range.

    The maximum polynomial degree is set to $8$, and the coefficients are inferred using FastARD~\cite{tipping2003fast},
    a sparse Bayesian regression method. The surrogate was trained and evaluated using
    BayesValidRox~\cite{kohlhaas2025bayesvalidrox}, a Python package for surrogate-assisted Bayesian validation of
    computational models.

    \subsection{Predictive accuracy}\label{subsec:surrogate_results}

    \cref{fig:surrogate_pred} compares the surrogate predictions with the DSMC results in the held-out test set at fixed
    reduced length $\eta=20$ and two accommodation coefficients: $\sigma=0.1$ (panel (a)) and $\sigma=0.8$ (panel (b)),
    with all four cross-sections overlaid. Surrogate predictions and DSMC conductance values are reported for each
    cross-section across the sampled rarefaction range. The BK-B baseline in panel (b) is fixed to the fully diffuse
    circular-tube case and therefore does not represent the cross-section-dependent variation in the DSMC data.

    \begin{figure*}[p]
        \centering
        \includegraphics[width=17cm,height=21.1cm,keepaspectratio]{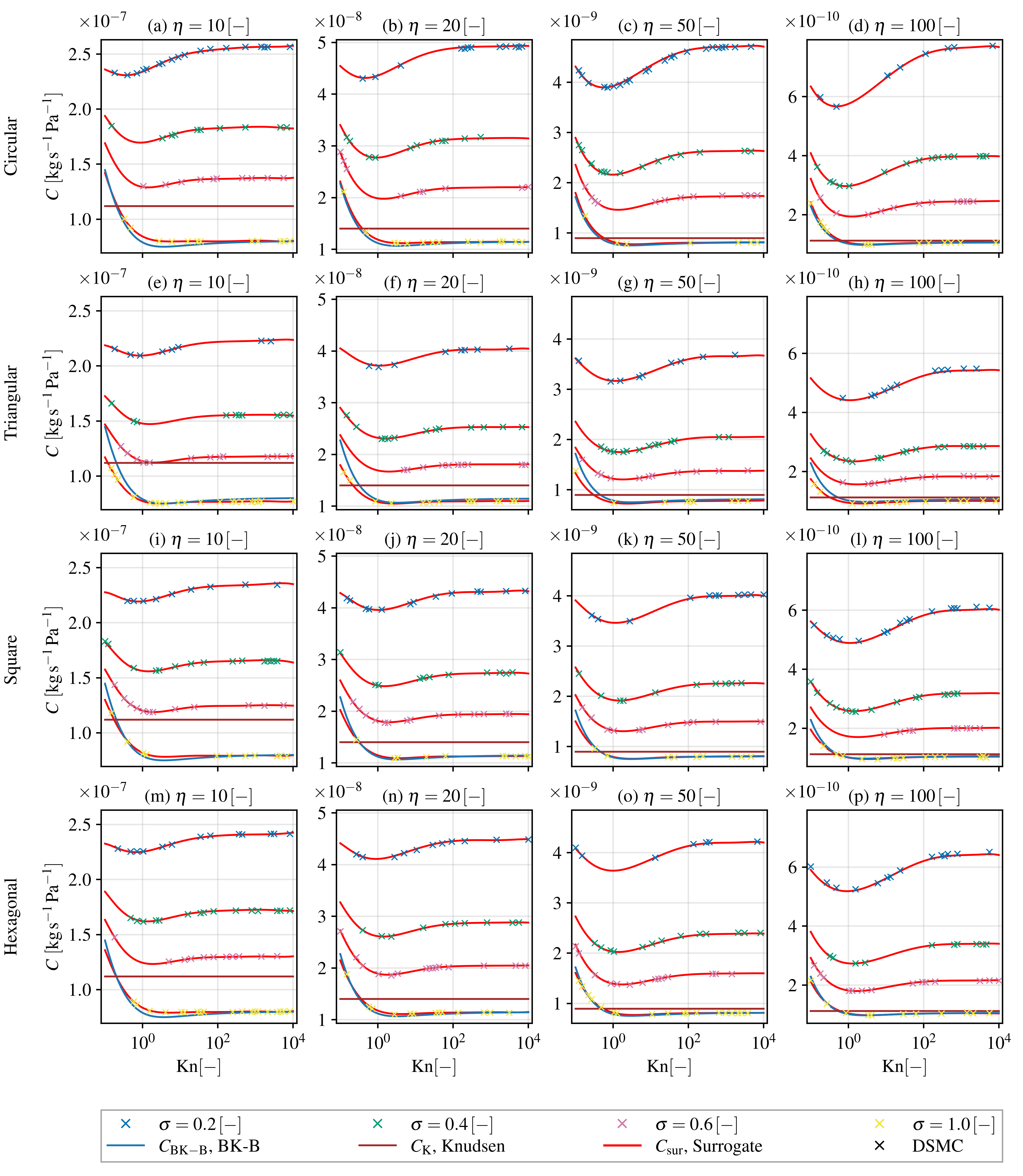}
        \caption{Surrogate comparison across cross-sectional shape, reduced length, and gas--surface accommodation.
        Conductance $C$ is plotted against $\Kn$ in a $4\times4$ grid: panels (a)--(d) show the circular
        cross-section, (e)--(h) the triangular cross-section, (i)--(l) the square cross-section, and (m)--(p)
            the hexagonal cross-section. From left to right, the columns correspond to $\eta=10,20,50,100$. Crosses
            denote held-out DSMC data at $\sigma=0.2,0.4,0.6,1.0$; curves denote the corresponding aPCE predictions
            $\Csur$ obtained from \cref{eq:apce}, the fully diffuse BK-B reference $\CBKB$ of \cref{eq:bkb}, and
            the Knudsen reference $\CK$ of \cref{subsec:fm}.\label{fig:comparison}}
    \end{figure*}

    \cref{fig:comparison} extends the comparison across both reduced length and gas--surface accommodation. The four
    rows separate the circular, triangular, square, and hexagonal cross-sections, while the columns span
    $\eta=10,20,50,100$. At each geometry and reduced length, the surrogate predictions and DSMC conductances are
    compared at $\sigma=0.2,0.4,0.6,1.0$; both exhibit the same ordering with gas--surface accommodation. The BK-B and
    Knudsen references are evaluated for the fully diffuse condition ($\sigma=1$).

    Every predicted conductance is evaluated against the corresponding DSMC conductance in the held-out test set;
    training records are excluded from this assessment. We measure the prediction error on the actual conductance scale
    via the mean absolute percentage error (MAPE),
    \begin{equation}\label{eq:mape}
        \mathrm{MAPE}=\frac{100}{n}\sum_{j=1}^{n}
        \frac{\big|\,\Csur^{(j)}-C_{\mathrm{DSMC}}^{(j)}\,\big|}
        {C_{\mathrm{DSMC}}^{(j)}}.
    \end{equation}

    The MAPE gives the absolute relative difference between the surrogate conductance $\Csur$ and the DSMC conductance
    $C_{\mathrm{DSMC}}$, averaged over the $n$ records in an evaluation set. Normalization by $C_{\mathrm{DSMC}}$
    permits aggregation across conductance values of different magnitudes.

    \cref{tab:surrogate_error} reports overall and condition-resolved MAPEs for the held-out test set and the two
    geometry-interpolation sets. The condition-resolved values are grouped by flow regime, reduced-length interval, and
    accommodation-coefficient interval.

    \begin{table*}[!t]
        \caption{Predictive accuracy of the aPCE surrogate for the held-out test, regular-polygon interpolation, and
        irregular-polygon interpolation sets. Each entry gives the MAPE in percent, followed by the number of
        records $n$ in parentheses. The condition-resolved values are marginal averages over the other inputs
        within each set.\label{tab:surrogate_error}}
        \centering

        \begin{ruledtabular}
            \begin{tabular}{llccc}
                & & \multicolumn{3}{c}{MAPE [\%] ($n$)} \\
                Diagnostic             & Category                     & Held-out test                                    & Regular-polygon set                                                              & Irregular-polygon set                                                                \\
                \hline
                Overall                & All records                  & \surrogateMapeHeldOutTest (\nHeldOutTestRecords) & \surrogateMapeRegularPolygonInterpolation (\nRegularPolygonInterpolationRecords) & \surrogateMapeIrregularPolygonInterpolation (\nIrregularPolygonInterpolationRecords) \\ \hline
                Flow regime            & Slip boundary ($\Kn\leq0.1$) & 0.70 (100)                                       & 1.69 (164)                                                                       & 0.98 (7)                                                                             \\
                & Transition ($0.1<\Kn\leq10$) & 0.40 (2\,033)                                    & 1.15 (328)                                                                       & 0.92 (95)                                                                            \\
                & Free molecular ($\Kn>10$)    & 0.29 (3\,147)                                    & 1.43 (508)                                                                       & 0.97 (138)                                                                           \\
                \hline
                Reduced length $\eta$  & $10\leq\eta<20$              & 0.26 (2\,655)                                    & 1.65 (544)                                                                       & 1.18 (106)                                                                           \\
                & $20\leq\eta<30$              & 0.33 (1\,045)                                    & 0.93 (218)                                                                       & 0.75 (55)                                                                            \\
                & $30\leq\eta<50$              & 0.38 (492)                                       & 0.77 (116)                                                                       & 0.60 (27)                                                                            \\
                & $50\leq\eta\leq100$          & 0.54 (1\,088)                                    & 1.57 (122)                                                                       & 0.86 (52)                                                                            \\
                \hline
                Accommodation $\sigma$ & $0\leq\sigma<0.2$            & 0.30 (948)                                       & 1.08 (215)                                                                       & 0.65 (53)                                                                            \\
                & $0.2\leq\sigma<0.4$          & 0.31 (922)                                       & 1.28 (195)                                                                       & 0.90 (43)                                                                            \\
                & $0.4\leq\sigma<0.6$          & 0.32 (964)                                       & 1.60 (198)                                                                       & 1.29 (40)                                                                            \\
                & $0.6\leq\sigma<0.8$          & 0.34 (952)                                       & 1.77 (201)                                                                       & 1.12 (44)                                                                            \\
                & $0.8\leq\sigma\leq1$         & 0.41 (1\,494)                                    & 1.18 (191)                                                                       & 0.90 (60)                                                                            \\
            \end{tabular}
        \end{ruledtabular}

    \end{table*}

    The overall MAPEs are $\surrogateMapeHeldOutTest\%$, $\surrogateMapeRegularPolygonInterpolation\%$, and
    $\surrogateMapeIrregularPolygonInterpolation\%$ for the held-out test, regular-polygon interpolation, and
    irregular-polygon interpolation sets, respectively. Every condition-resolved MAPE remains below $1\%$ for the
    held-out set and below $2\%$ for both geometry-interpolation sets.

    Within the DSMC parameter domain of \cref{subsec:domain} and the evaluated shape-descriptor range,
    \cref{tab:surrogate_error} shows consistently low prediction errors across the evaluated flow regimes, reduced
    lengths, accommodation coefficients, and cross-sectional geometries. In particular, the low errors for regular and
    irregular polygons excluded from training demonstrate the effectiveness of the normalized-perimeter descriptor.

    Therefore, the surrogate model can accurately predict conductance across both trained and previously excluded
    cross-sectional geometries.

    \subsection{Global sensitivity}\label{subsec:surrogate_sobol}

    We analyze the influence of the input parameters on the predicted conductance by variance-based global sensitivity
    analysis via Sobol' indices. Using SALib \cite{Herman2017,Iwanaga2022}, we generate a scrambled Sobol design with a
    base sample size of $2^{14}$ over the observed ranges of the four inputs, treating them as independent and uniformly
    distributed. At each sample, the surrogate prediction of $\log_{10}\Tcal$ is converted to the dimensional
    conductance $\Csur$ using the corresponding orifice conductance before the sensitivity indices are estimated.

\begin{figure}[!htbp]
        \centering
        \includegraphics[width=8.5cm]{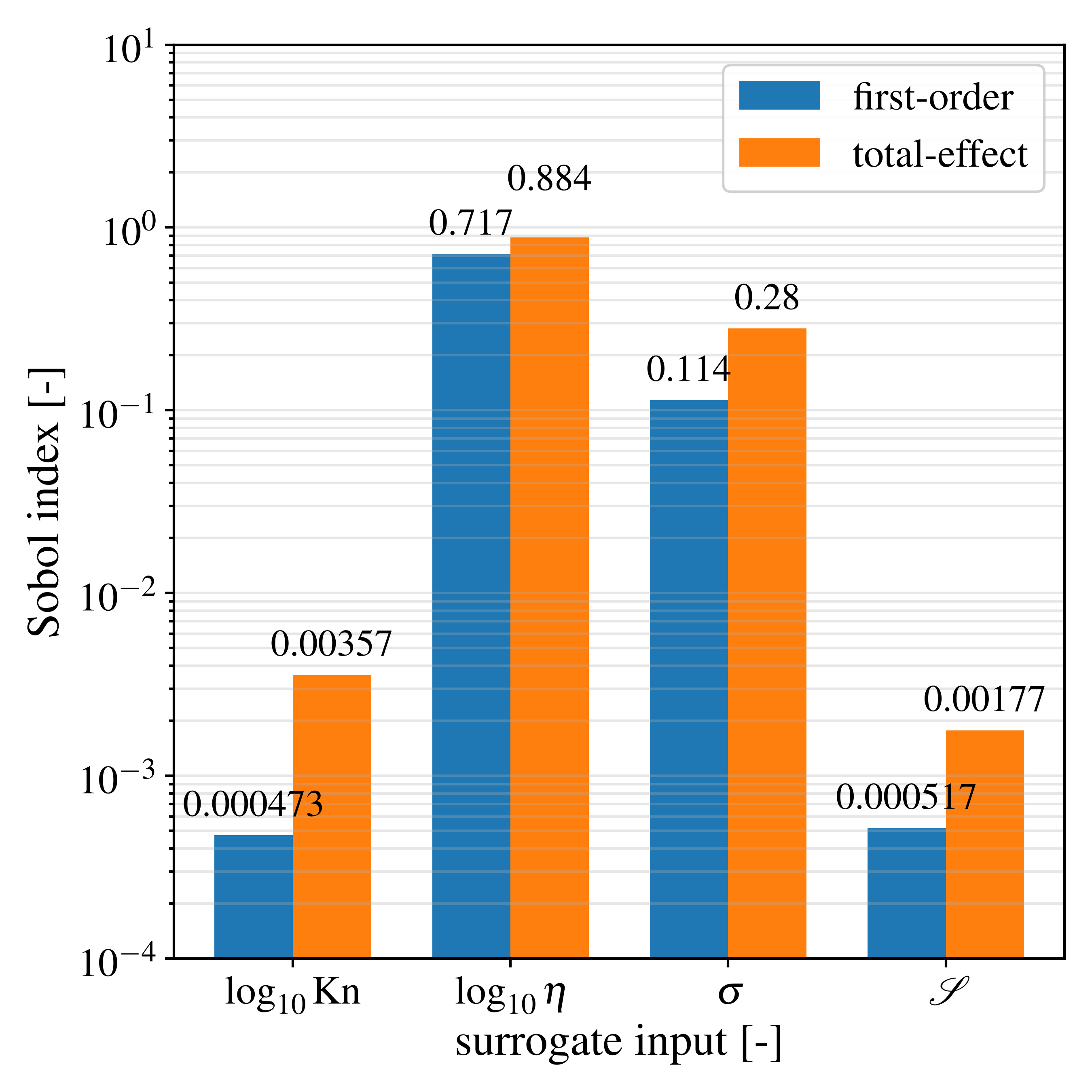}
        \caption{Global sensitivity of the surrogate-predicted dimensional conductance $\Csur$ to the four inputs.
        First-order $\SobolFirst$ and total-effect $\SobolTotal$ Sobol' indices for the inputs
            $(\log_{10}\Kn,\log_{10}\eta,\sigma,\Sfactor)$ of \cref{eq:xinput}, estimated by sampling the surrogate
            over the observed input ranges. The indices span more than two orders of magnitude, hence the
            logarithmic axis; every bar is annotated with its value.\label{fig:sobol}}
    \end{figure}

    We investigate the first-order Sobol' indices $\SobolFirst$, which quantify the fraction of output variance
    attributable to each input alone, and the total-effect Sobol' indices $\SobolTotal$, which additionally include all
    interactions involving that input. \cref{fig:sobol} reports these indices for the four inputs of \cref{eq:xinput}.

    The variance in $\Csur$ is governed primarily by the reduced length, whose total-effect index is
    $\sobolTotalLogEta$. Since the tube length is held fixed and $\eta=L/\Req$, variation in $\eta$ affects both the
    transmission and the dimensional orifice-conductance scale $\Corif\propto\Req^2$. Accordingly, the dominant index
    cannot be attributed solely to transmission. The accommodation coefficient is the second-largest contributor, with a
    total-effect index of $\sobolTotalSigma$, consistent with the pronounced wall-interaction effect identified in
    \cref{subsec:eff_sigma}. By contrast, rarefaction and the normalized-perimeter descriptor $\Sfactor$ make only
    marginal contributions, with total-effect indices of $\sobolTotalLogKn$ and $\sobolTotalShapeFactor$, respectively.
    The small total-effect index for $\log_{10}\Kn$ is specific to the selected input domain: a substantial portion of
    the sampled $\Kn$ range lies on the free-molecular plateau, where the transmission depends only weakly on $\Kn$. The
    magnitude of the $\Sfactor$ index represents only its domain-averaged contribution under the adopted input measure.
    As shown in \cref{subsec:eff_shape}, conductance differences among the cross-sectional shapes increase as the walls
    become more diffuse and therefore cannot be neglected.

    The gaps between the first-order and total-effect indices are appreciable for $\log_{10}\eta$ and $\sigma$,
    indicating non-negligible interactions involving these inputs. Because second-order indices were not calculated, the
    present analysis does not resolve the contributions of individual input pairs.

    \raggedbottom

    \section{Conclusion}\label{sec:conclusion}

    Rarefied-gas conductance in finite tubes was characterized by DSMC simulations. The primary DSMC dataset covered
    $0.1\leq\Kn\leq10^4$, $\eta\in[10,100]$, and $\sigma\in[0,1]$ for equal-area circular, triangular, square, and
    hexagonal cross-sections. A sparse Bayesian aPCE surrogate was trained using these data. The BK-B formulation was
    considered separately as an analytical comparison baseline for fully diffuse circular tubes. For this condition, its
    free-molecular MAPEs are  $\bkbMapeFreeMolecularEtaTen\%$ at $\eta=10$ and $\bkbMapeFreeMolecularEtaHundred\%$ at
    $\eta=100$; the corresponding transition-regime MAPEs are  $\bkbMapeTransitionEtaTen\%$ and
    $\bkbMapeTransitionEtaHundred\%$, respectively. The larger transition-regime discrepancies, particularly at
    $\eta=10$, together with the restriction of BK-B to fully diffuse circular tubes, limit its use to an analytical
    reference for that condition.

    The DSMC results demonstrate that the effect of cross-sectional shape depends on gas--surface accommodation. At
    $\eta=100$, the conductance spread among the four equal-area shapes remains below $\specShapeSpreadBoundPct\%$ for
    specular walls. For fully diffuse walls, the triangular-tube conductance is lower than the circular-tube value by
    $\diffTriCircleFreeMolMeanDeficitPct\%$ on average in the free-molecular regime and by
    $\diffTriCircleTransitionMeanDeficitPct\%$ on average in the transition regime, reaching
    $\diffTriCircleSlipDeficitPct\%$ at the sampled slip-regime boundary. The shape differences therefore become more
    pronounced as the walls become diffuse and cannot be neglected when representing conductance across the sampled
    accommodation range; they are not represented by the BK-B baseline. For the adopted input measure, the Sobol'
    analysis identifies reduced length and accommodation as the leading contributors to variance in dimensional
    conductance. The small, domain-averaged total-effect index of the shape descriptor does not imply that
    cross-sectional effects are negligible under diffuse-wall conditions.

    Each analytical model considered here covers a subset of the parameter space. The surrogate captures
    the interactions among all four inputs in a single expression.
    With $\log_{10}\Kn$, $\log_{10}\eta$, $\sigma$, and $\Sfactor$ as input variables, the aPCE yields overall MAPEs of
    $\surrogateMapeHeldOutTest\%$ for the held-out test set and $\surrogateMapeRegularPolygonInterpolation\%$ and
    $\surrogateMapeIrregularPolygonInterpolation\%$ for the independently sampled regular- and irregular-polygon
    interpolation sets, respectively. All condition-resolved MAPEs are below $1\%$ for the held-out set and below $2\%$
    for both interpolation sets. Taken together, the held-out and geometry-interpolation results show that, within the
    sampled descriptor range, the surrogate model accurately reproduces DSMC conductances for the evaluated
    cross-sections, including independently simulated regular and irregular polygons absent from training.

    Building on the present work, three extensions can be considered. First, the BK-B results in \cref{subsec:bkb} show
    that a simple Berman-to-Knudsen factor improves the BK description of finite tubes; the same correction could
    therefore be introduced into other BK-based models with minimal modification. Second, the scalar shape descriptor in
    \cref{subsubsec:shape_descriptor} could be augmented with Minkowski functionals and rotation-invariant
    Minkowski-tensor descriptors \cite{chiu2013stochastic,schneider2008stochastic,schroederturk2013}, allowing future
    surrogates to resolve geometries that share the present descriptor as suitable DSMC data become available. Finally,
    the surrogate could provide DSMC-informed local conductances in pore-network models. In these models, a complex pore
    space is reduced to interconnected elements, and macroscopic transport is obtained by enforcing mass balance using
    the conductance assigned to each element. Ma et al. constructed these conductances by superposing Darcy, slip, and
    Knudsen contributions and demonstrated the approach for a reconstructed three-dimensional shale pore space
    \cite{ma2014}. In the rarefied range considered here, the present surrogate could instead provide an element closure
    that retains the coupled dependencies represented in \cref{eq:xinput}, including the richer geometric description
    proposed above. This would strengthen the kinetic basis of network-scale predictions without requiring a full-domain
    DSMC simulation of the entire pore space.

    \begin{acknowledgments}
        This work was funded by the Deutsche Forschungsgemeinschaft
        (DFG, German Research Foundation) -- Project-ID 516238647 –
        SFB 1667/1 (ATLAS: Advancing Technologies of Very Low Altitude Satellites)
        \cite{fasoulas2026atlas}.
    \end{acknowledgments}

    \section*{Data Availability}

    The data, including input files to the DSMC simulations and figure-producing scripts, will be deposited in DaRUS,
    the Data Repository of the University of Stuttgart, before publication.

    \section*{References}

    \vspace{-5pt}
    \bibliography{references}

@PREAMBLE{
 "\providecommand{\noopsort}[1]{}"
 # "\providecommand{\singleletter}[1]{#1}%"
}

@ARTICLE{vanessen1976,
   author       = "van Essen, D. and Heerens, W. Chr.",
   title        = "On the transmission probability for molecular gas flow through a tube",
   journal      = "Journal of Vacuum Science and Technology",
   volume       = "13",
   number       = "6",
   pages        = "1183--1187",
   year         = "1976",
   doi          = "10.1116/1.569064",
}

@ARTICLE{venema1973,
   author       = "Venema, A.",
   title        = "The flow of highly rarefied gases",
   journal      = "Philips Technical Review",
   volume       = "33",
   number       = "2",
   pages        = "43--49",
   year         = "1973",
}

@ARTICLE{beskok1999,
   author       = "Beskok, Ali and Karniadakis, George Em",
   title        = "{REPORT}: A Model for Flows in Channels, Pipes, and Ducts at Micro and Nano Scales",
   journal      = "Microscale Thermophysical Engineering",
   volume       = "3",
   number       = "1",
   pages        = "43--77",
   year         = "1999",
   doi          = "10.1080/108939599199864",
}

@ARTICLE{maxwell1879,
   author       = "Maxwell, James Clerk",
   title        = "{VII}. On stresses in rarified gases arising from inequalities of temperature",
   journal      = "Philosophical Transactions of the Royal Society of London",
   volume       = "170",
   pages        = "231--256",
   year         = "1879",
   doi          = "10.1098/rstl.1879.0067",
}

@ARTICLE{li2013,
   author       = "Li, Yanwu and Chen, Xuekang and Wang, Lanxi and Guo, Lei and Li, Yajuan",
   title        = "Molecular flow transmission probabilities of any regular polygon tubes",
   journal      = "Vacuum",
   volume       = "92",
   pages        = "81--84",
   year         = "2013",
   doi          = "10.1016/j.vacuum.2012.11.013",
}

@ARTICLE{Civan2010,
   author       = "Civan, Faruk",
   title        = "Effective Correlation of Apparent Gas Permeability in Tight Porous Media",
   journal      = "Transport in Porous Media",
   volume       = "82",
   number       = "2",
   pages        = "375--384",
   year         = "2010",
   doi          = "10.1007/s11242-009-9432-z",
}

@ARTICLE{Zhao2020,
   author       = "Zhao, Jianlin and Kang, Qinjun and Wang, Youping and Yao, Jun and Zhang, Lei and Yang, Yongfei",
   title        = "Viscous Dissipation and Apparent Permeability of Gas Flow in Nanoporous Media",
   journal      = "Journal of Geophysical Research: Solid Earth",
   volume       = "125",
   number       = "2",
   pages        = "e2019JB018667",
   year         = "2020",
   doi          = "10.1029/2019JB018667",
}

@ARTICLE{Chen2024,
   author       = "Chen, Shuai and Peng, Xulin",
   title        = "A novel apparent permeability model for shale considering the influence of multiple transport mechanisms",
   journal      = "Physics of Fluids",
   volume       = "36",
   number       = "1",
   pages        = "012018",
   year         = "2024",
   doi          = "10.1063/5.0181882",
}

@ARTICLE{clausing1932,
   author       = "Clausing, P.",
   title        = "{{\"U}ber die Str{\"o}mung sehr verd{\"u}nnter Gase durch R{\"o}hren von beliebiger L{\"a}nge}",
   journal      = "Annalen der Physik",
   volume       = "404",
   number       = "8",
   pages        = "961--989",
   year         = "1932",
   doi          = "10.1002/andp.19324040804",
}

@TECHREPORT{demarcus1957,
   author       = "DeMarcus, W. C.",
   title        = "The problem of {Knudsen} flow. Part {III}. Solutions for one-dimensional systems",
   institution  = "Union Carbide Nuclear Company, Oak Ridge Gaseous Diffusion Plant",
   address      = "Oak Ridge, Tennessee",
   type         = "Tech. Rep.",
   number       = "K-1302, Part 3",
   year         = "1957",
   doi          = "10.2172/4330798",
}

@ARTICLE{berman1965,
   author       = "Berman, A. S.",
   title        = "Free Molecule Transmission Probabilities",
   journal      = "Journal of Applied Physics",
   volume       = "36",
   number       = "10",
   pages        = "3356",
   year         = "1965",
   doi          = "10.1063/1.1702984",
}

@ARTICLE{smoluchowski1910,
   author       = "von Smoluchowski, Marian",
   title        = "{Zur kinetischen Theorie der Transpiration und Diffusion verd{\"u}nnter Gase}",
   journal      = "Annalen der Physik",
   volume       = "338",
   number       = "16",
   pages        = "1559--1570",
   year         = "1910",
   doi          = "10.1002/andp.19103381623",
}

@BOOK{bird1994,
   author       = "Bird, Graeme Austin",
   title        = "Molecular Gas Dynamics and the Direct Simulation of Gas Flows",
   series       = "Oxford Engineering Science Series",
   number       = "42",
   publisher    = "Clarendon Press",
   address      = "Oxford",
   year         = "1994",
   isbn         = "978-0-19-856195-8",
   doi          = "10.1093/oso/9780198561958.001.0001",
}

@INCOLLECTION{cercignani1988,
   author       = "Cercignani, Carlo",
   title        = "The {Boltzmann} Equation",
   booktitle    = "The {Boltzmann} Equation and Its Applications",
   series       = "Applied Mathematical Sciences",
   volume       = "67",
   pages        = "40--103",
   publisher    = "Springer-Verlag",
   address      = "New York",
   year         = "1988",
   doi          = "10.1007/978-1-4612-1039-9_2",
}

@ARTICLE{10.1115/1.2354525,
   author       = "Le, M. and Hassan, I. and Esmail, N.",
   title        = "{DSMC} Simulation of Subsonic Flows in Parallel and Series Microchannels",
   journal      = "Journal of Fluids Engineering",
   volume       = "128",
   number       = "6",
   pages        = "1153--1163",
   year         = "2006",
   doi          = "10.1115/1.2354525",
}

@ARTICLE{10.1115/1.3139105,
   author       = "Roohi, Ehsan and Darbandi, Masoud and Mirjalili, Vahid",
   title        = "Direct Simulation {Monte Carlo} Solution of Subsonic Flow Through Micro/Nanoscale Channels",
   journal      = "Journal of Heat Transfer",
   volume       = "131",
   number       = "9",
   pages        = "092402",
   year         = "2009",
   doi          = "10.1115/1.3139105",
}

@ARTICLE{alexeenko2005reconsideration,
   author       = "Alexeenko, Alina A. and Gimelshein, Sergey F. and Levin, Deborah A.",
   title        = "Reconsideration of low {Reynolds} number flow-through constriction microchannels using the {DSMC} method",
   journal      = "Journal of Microelectromechanical Systems",
   volume       = "14",
   number       = "4",
   pages        = "847--856",
   year         = "2005",
   doi          = "10.1109/JMEMS.2005.846040",
}

@ARTICLE{white2013dsmc,
   author       = "White, Craig and Borg, Matthew K. and Scanlon, Thomas J. and Reese, Jason M.",
   title        = "A {DSMC} investigation of gas flows in micro-channels with bends",
   journal      = "Computers \& Fluids",
   volume       = "71",
   pages        = "261--271",
   year         = "2013",
   doi          = "10.1016/j.compfluid.2012.10.023",
}

@ARTICLE{homolle2007low,
   author       = "Homolle, Thomas M. M. and Hadjiconstantinou, Nicolas G.",
   title        = "A low-variance deviational simulation {Monte Carlo} for the {Boltzmann} equation",
   journal      = "Journal of Computational Physics",
   volume       = "226",
   number       = "2",
   pages        = "2341--2358",
   year         = "2007",
   doi          = "10.1016/j.jcp.2007.07.006",
}

@ARTICLE{knudsen1909,
   author       = "Knudsen, Martin",
   title        = "{Die Gesetze der Molekularstr{\"o}mung und der inneren Reibungsstr{\"o}mung der Gase durch R{\"o}hren}",
   journal      = "Annalen der Physik",
   volume       = "333",
   number       = "1",
   pages        = "75--130",
   year         = "1909",
   doi          = "10.1002/andp.19093330106",
}

@ARTICLE{anisimov1968,
   author       = "Anisimov, S. I.",
   title        = "Vaporization of metal absorbing laser radiation",
   journal      = "Soviet Physics JETP",
   volume       = "27",
   number       = "1",
   pages        = "182--183",
   year         = "1968",
   url          = "https://www.jetp.ras.ru/cgi-bin/dn/e_027_01_0182.pdf",
}

@ARTICLE{munz2014piclas,
   author       = "Munz, Claus-Dieter and Auweter-Kurtz, Monika and Fasoulas, Stefanos and Mirza, Asim and Ortwein, Philip and Pfeiffer, Marcel and Stindl, Torsten",
   title        = "Coupled {Particle-In-Cell} and Direct Simulation {Monte Carlo} method for simulating reactive plasma flows",
   journal      = "Comptes Rendus M{\'e}canique",
   volume       = "342",
   number       = "10--11",
   pages        = "662--670",
   year         = "2014",
   doi          = "10.1016/j.crme.2014.07.005",
}

@ARTICLE{fasoulas2019piclas,
   author       = "Fasoulas, Stefanos and Munz, Claus-Dieter and Pfeiffer, Marcel and Beyer, Julian and Binder, Tilman and Copplestone, Stephen and Mirza, Asim and Nizenkov, Paul and Ortwein, Philip and Reschke, Wladimir",
   title        = "Combining particle-in-cell and direct simulation {Monte Carlo} for the simulation of reactive plasma flows",
   journal      = "Physics of Fluids",
   volume       = "31",
   number       = "7",
   pages        = "072006",
   year         = "2019",
   doi          = "10.1063/1.5097638",
}

@ARTICLE{padilla2009assessment,
   author       = "Padilla, Jose F. and Boyd, Iain D.",
   title        = "Assessment of Gas-Surface Interaction Models for Computation of Rarefied Hypersonic Flow",
   journal      = "Journal of Thermophysics and Heat Transfer",
   volume       = "23",
   number       = "1",
   pages        = "96--105",
   year         = "2009",
   doi          = "10.2514/1.36375",
}

@ARTICLE{oladyshkin2012,
   author       = "Oladyshkin, Sergey and Nowak, Wolfgang",
   title        = "Data-driven uncertainty quantification using the arbitrary polynomial chaos expansion",
   journal      = "Reliability Engineering \& System Safety",
   volume       = "106",
   pages        = "179--190",
   year         = "2012",
   doi          = "10.1016/j.ress.2012.05.002",
}

@BOOK{forrester2008,
   author       = "Forrester, Alexander I. J. and S{\'o}bester, Andr{\'a}s and Keane, Andy J.",
   title        = "Engineering Design via Surrogate Modelling: A Practical Guide",
   publisher    = "John Wiley \& Sons, Ltd.",
   address      = "Chichester, West Sussex, England",
   edition      = "1st",
   year         = "2008",
   isbn         = "978-0-470-06068-1",
   doi          = "10.1002/9780470770801",
}

@INPROCEEDINGS{tipping2003fast,
   author       = "Tipping, Michael E. and Faul, Anita C.",
   title        = "{Fast marginal likelihood maximisation for sparse Bayesian models}",
   booktitle    = "International workshop on artificial intelligence and statistics",
   pages        = "276--283",
   organization = "PMLR",
   year         = "2003",
}

@ARTICLE{kohlhaas2025bayesvalidrox,
   author       = "Kohlhaas, Rebecca and Oreamuno, Maria Fernanda Morales and Mohammadi, Farid and Lacheim, Alina",
   title        = "{BayesValidRox} 2.0.0",
   journal      = "Journal of Data- and Knowledge-integrated Simulation Science",
   year         = "2025",
   doi          = "10.46298/jodakiss.15337",
}

@ARTICLE{Herman2017,
   author       = "Herman, Jon and Usher, Will",
   title        = "{SALib}: An open-source {Python} library for Sensitivity Analysis",
   journal      = "The Journal of Open Source Software",
   volume       = "2",
   number       = "9",
   pages        = "97",
   year         = "2017",
   doi          = "10.21105/joss.00097",
}

@ARTICLE{Iwanaga2022,
   author       = "Iwanaga, Takuya and Usher, William and Herman, Jonathan",
   title        = "Toward {SALib} 2.0: {Advancing} the accessibility and interpretability of global sensitivity analyses",
   journal      = "Socio-Environmental Systems Modelling",
   volume       = "4",
   pages        = "18155",
   year         = "2022",
   doi          = "10.18174/sesmo.18155",
}

@BOOK{chiu2013stochastic,
   author       = "Chiu, S. N. and Stoyan, D. and Kendall, W. S. and Mecke, J.",
   title        = "Stochastic Geometry and Its Applications",
   series       = "Wiley Series in Probability and Statistics",
   publisher    = "Wiley",
   year         = "2013",
   isbn         = "9781118658253",
   url          = "https://books.google.de/books?id=825NfM6Nc-EC",
}

@BOOK{schneider2008stochastic,
   author       = "Schneider, Rolf and Weil, Wolfgang",
   title        = "Stochastic and Integral Geometry",
   publisher    = "Springer-Verlag",
   address      = "Berlin, Heidelberg",
   year         = "2008",
   isbn         = "978-3-540-78858-4",
   doi          = "10.1007/978-3-540-78859-1",
}

@ARTICLE{schroederturk2013,
   author       = "Schr{\"o}der-Turk, G. E. and Mickel, W. and Kapfer, S. C. and Schaller, F. M. and Breidenbach, B. and Hug, D. and Mecke, K.",
   title        = "Minkowski Tensors of Anisotropic Spatial Structure",
   journal      = "New Journal of Physics",
   volume       = "15",
   number       = "8",
   pages        = "083028",
   year         = "2013",
   doi          = "10.1088/1367-2630/15/8/083028",
}

@ARTICLE{ma2014,
   author       = "Ma, Jingsheng and Sanchez, Juan Pablo and Wu, Kejian and Couples, Gary D. and Jiang, Zeyun",
   title        = "A pore network model for simulating non-ideal gas flow in micro- and nano-porous materials",
   journal      = "Fuel",
   volume       = "116",
   pages        = "498--508",
   year         = "2014",
   doi          = "10.1016/j.fuel.2013.08.041",
}

@ARTICLE{fasoulas2026atlas,
   author       = "Fasoulas, Stefanos and Pagan, Adam S. and Traub, Constantin and Annigh{\"o}fer, Bj{\"o}rn and Barz, Stefanie and Beck, Andrea and Cunis, Torbj{\o}rn and Dekorsy, Thomas and Essig, Stephanie and Fichter, Walter and Flemisch, Bernd and Herdrich, Georg and Hobiger, Thomas and Kallfass, Ingmar and K{\"a}stner, Johannes and Klinkner, Sabine and Lamanna, Grazia and L{\"o}hle, Stefan and Pfeiffer, Marcel and Poser, Rico and Roth, Johannes and Saliba, Michael and Schneider, Martin and Sneeuw, Nico and Wagner, Gerd",
   title        = "Motivation, structure and goals of the {Collaborative Research Centre 1667}: Advancing Technologies of very Low-Altitude Satellites---{ATLAS}",
   journal      = "CEAS Space Journal",
   volume       = "18",
   pages        = "357--380",
   year         = "2026",
   doi          = "10.1007/s12567-025-00687-8",
}

\end{document}